\documentclass[prl,twocolumn,showpacs,nofootinbib,preprintnumbers,amsmath,amssymb,aps,longbibliography,superscriptaddress]{revtex4-2}
\usepackage[T1]{fontenc}
\usepackage[utf8]{inputenc}
\usepackage{subfigure, lmodern, amsmath,amssymb, graphicx, pifont, adjustbox, bm, xcolor}
\usepackage{amsfonts}
\usepackage{amsthm}
\usepackage{comment}
\usepackage{mathtools}
\usepackage{float}
\usepackage{longtable}
\usepackage{graphicx, subfigure}
\usepackage{xcolor}
\usepackage{tikz}
\usepackage{enumitem}
\usepackage{dsfont}
\usepackage{soul}
\usepackage{tikz}
\usepackage[italicdiff]{physics}
\usetikzlibrary{arrows.meta, positioning, decorations.pathreplacing, calc}
\usetikzlibrary{shapes.geometric}

\renewcommand{\imath}{\mathrm{i}}

\makeatletter\g@addto@macro\bfseries{\boldmath}\makeatother
 
\usepackage[colorlinks=true, citecolor=blue, urlcolor=blue, linkcolor=blue, breaklinks=true, pdfpagelabels=false]{hyperref}

\newcommand{\appendixref}[1]{\hyperref[#1]{appendix~\ref{#1}}}
\def\equationautorefname~#1\null{eq.\,(#1)\null}
 
\newcommand{\ie}{\begin{equation}\begin{aligned}}
\newcommand{\fe}{\end{aligned}\end{equation}}

\usepackage{cleveref}
\crefname{appendix}{App.}{Apps.}
\crefname{equation}{Eq.}{Eqs.}
\crefname{figure}{Fig.}{Figs.}
\crefname{table}{Tab.}{Tabs.}
\crefname{section}{Sec.}{Secs.}
\crefname{definition}{Definition}{Definition}
\crefname{lemma}{Lemma}{Lemma}
\crefname{theorem}{Theorem}{Theorem}
\crefname{proposition}{Proposition}{Proposition}
\crefname{corollary}{Corollary}{Corollary}
 
\begin{document}
 
\title{Priming black-hole perturbations for the strong field}
\date{\today}
 
\author{Julio Parra-Martinez}
\affiliation{
Institut des Hautes Etudes Scientifiques, 91440 Bures-sur-Yvette, France}

\author{Zihan Zhou}
\affiliation{Department of Physics, Princeton University, Princeton, New Jersey 08544, USA}

\begin{abstract}
We compute the multipolar waveform of a test mass on an equatorial circular orbit around a Kerr black hole to 500th post-Newtonian (PN) order, leveraging properties of the recent factorization of Cipriani \emph{et al.} with finite-field arithmetic and rational reconstruction. We find that the PN series has a finite domain of convergence, limited by a branch point of the renormalized angular momentum. For the quadrupole, the PN series ceases to converge before the orbit reaches the innermost stable circular orbit (ISCO) for spins above about $0.77$. This branch point is not a true singularity of the waveform. By constructing quantities that are single-valued around it, we are able to extend the domain of convergence of the PN expansion and reproduce the numerical Teukolsky waveform within numerical precision through the Schwarzschild light ring, and to 11 digits through the ISCO of a Kerr black hole of spin $0.9$. Our methods pave the way toward high-precision analytical predictions of extreme-mass-ratio inspirals in the strong-field regime.
\end{abstract}

\maketitle

\textbf{\textit{Introduction}}--- Gravitational wave physics is entering a precision era. High signal-to-noise gravitational wave observations, exemplified by GW250114~\cite{GW250114}, probe gravity in the strong field and demand increasingly accurate waveforms. The Einstein Telescope~\cite{Punturo:2010zz} and Cosmic Explorer~\cite{Reitze:2019iox} will require waveform models at least an order of magnitude more accurate than today's~\cite{Purrer:2019jcp,Kapil:2024zdn}, and extreme-mass-ratio systems observed by LISA~\cite{Amaro-Seoane:2017drz} will probe black hole spacetimes requiring phase errors well below one radian over inspirals spanning $10^5$ wave cycles~\cite{Hinderer:2008dm,Miller:2020bft}. The traditional analytical approach to gravitational waveforms is the post-Newtonian (PN) expansion, valid in the weak-field, slow-motion regime~\cite{Blanchet:2013haa}. Yet basic questions remain: does the PN series converge and, if so, where? Can it be resummed to reach the strong field regime~\cite{Buonanno:1998gg,Buonanno:2000ef,Damour:2007xr,Damour:2008gu,Ivanov:2025ozg,Chang:2026sommerfeld,Cipriani:2026xmx}?

\begin{figure}[t]
\centering
\includegraphics[width=0.5\textwidth]{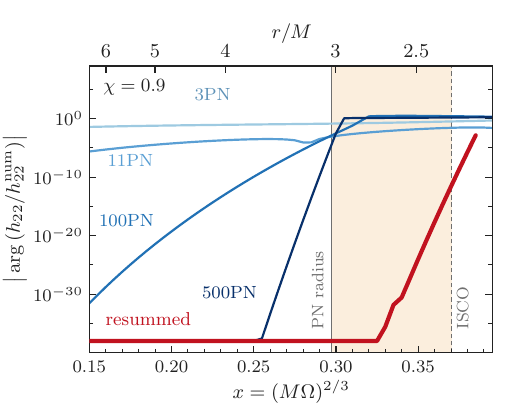}
\caption{Phase error of the analytical resummation $(2,2)$ mode of a test mass on a prograde circular orbit around a Kerr black hole with $\chi=0.9$, relative to a numerical solution $h^{\rm num}_{22}$ of the Teukolsky equation. Blue: runcated PN series. Red: the resummed waveform. Shaded: stable circular orbits between the point where the PN series diverges, $x=0.2975$ ($r_0=3.03M$), and the ISCO, $x=0.3704$ ($r_0=2.32M$). At the ISCO the resummed waveform remains accurate to $5\times10^{-12}$. Values below $10^{-38}$ are not shown, as in \cref{fig:fake,fig:kerr-fake}. Top axis: the Boyer--Lindquist orbital radius.}
\label{fig:kerr-phase}
\end{figure}

The simplest setting in which to address these questions is the extreme-mass-ratio limit, where black-hole perturbation theory describes the motion and radiation of a small mass around a black hole~\cite{Barack:2018yvs,Pound:2021qin}. In this Letter we leverage the structure of the waveform revealed by Cipriani \emph{et al.} in Ref.~\cite{Cipriani:2026xmx}, which enables us to use a new technique to compute the waveform of a test mass on a circular orbit around a Kerr black hole to high order in the PN expansion: fast finite-field multi-modular arithmetic and  rational reconstruction, well known from the study of Feynman integrals \cite{vonManteuffel:2014ixa,Peraro:2016wsq,Peraro:2019svx}.  We demonstrate the application of this method by computing to 500PN multipolar waveform modes with  $\ell=m$ at ten values of the spin, $\chi=0,0.1,\dots,0.9$. Using this result, we accurately determine where the PN series converges, and explain how to use the analytic structure of the waveform to resum it and extend its convergence beyond this domain. Our method can easily get to higher PN orders, but we find that 500PN is sufficient to answer the questions above, and to obtain resumed analytical results that match numerical solutions of the Teukolsky equation~\cite{Teukolsky:1973ha} well into the strong field (see \cref{fig:kerr-phase} for the phase error).

\textbf{\textit{Factorized waveform}}---We consider a test mass on a prograde circular orbit in the equatorial plane of a Kerr black hole with spin $\chi=a/M$ (we set $G=1$). With $\Omega$ the orbital frequency, the PN expansion parameter is $x=(M\Omega)^{2/3}$, and the $(\ell,m)$ mode radiates at $\omega=m\Omega$, so that $M\omega=m\,x^{3/2}$.

We are interested in the multipolar waveform $h_{\ell m}$, which is a solution of the Teukolsky equation~\cite{Teukolsky:1973ha} with $s=-2$ in the spin-weighted spheroidal basis, sourced by the point mass.  For the modes of interest, the waveform can be written as:
\begin{equation}\label{eq:factorization}
h_{\ell m}=h^{(N)}_{\ell m}\hat S^{(P)}\,\tfrac{\Gamma(2\ell+2)}{\Gamma(\ell-1)}(4M\omega)^{2iM\omega}\big[H_\nu+H_{-\nu-1}\big],
\end{equation}
where
\begin{align}\label{eq:H-def}
\begin{aligned}
H_\nu&\equiv(2\omega r_0)^{\nu-\ell}\nu^P \frac{T_\nu\,f_{\ell m}\,e^{i\delta_{\ell m}}}{1-\Lambda},\\
H_{-\nu-1}&\equiv(2\omega r_0)^{-\nu-1-\ell}(-1-\nu)^P\frac{T_{-\nu-1}\,\tilde f_{\ell m}\,e^{i\tilde\delta_{\ell m}}}{1-\Lambda^{-1}}, 
\end{aligned}
\end{align}
where $P=0 (1)$ for $\ell+m$ even (odd), and
\begin{equation}\label{eq:T}
T_\nu=e^{\pi\epsilon/2-i\pi(\nu-\ell)/2}\,\frac{\Gamma(\nu-1-i\epsilon)}{\Gamma(2\nu+2)} .
\end{equation} 
Here, $\epsilon\equiv 2M \omega$, $h^{(N)}_{\ell m}$ is the Newtonian multipole and $\hat S^{(P)}$ is the energy ($P=0$) or the Newton-normalized angular momentum ($P=1$) along circular orbits.  The two contributions $H_\nu$ and $H_{-\nu-1}$ in \cref{eq:factorization} reflect the two Mano--Suzuki--Takasugi (MST) solutions \cite{Mano:1996vt,Sasaki:2003xr}, with exponents $\nu$ and $-\nu-1$, where $\nu$ is the renormalized angular momentum. Here $r_0=M x^{-1}(1-\chi x^{3/2})^{2/3}$ is the Boyer--Lindquist orbital radius. The factor $\Lambda$ controls the spectrum of quasinormal modes: their frequencies are the solutions of $\Lambda=1$, where both $H_\nu$ and $H_{-\nu-1}$ have a pole. Its explicit expression is given in \cref{eq:wf-Lambda} of the Supplemental Material. \cref{eq:factorization} is an improved version of the factorization formula used in Ref.~\cite{Cipriani:2026xmx}, which will manifests some of the structure used below. In particular, the formula is symmetric under the exchange of the two solutions: $\nu\to-\nu-1$, together with $f_{\ell m}e^{i\delta_{\ell m}}\leftrightarrow\tilde f_{\ell m}e^{i\tilde\delta_{\ell m}}$ and $\Lambda\to1/\Lambda$.

The key observation of Ref.~\cite{Cipriani:2026xmx} is that the $T_\nu$ and $(2\omega r_0)^{\nu-\ell}$, and the corresponding factors with $\nu \to -1-\nu$ in Eq.~\eqref{eq:factorization} contain all logarithms of $x$ and all transcendental numbers, whereas the amplitudes $f_{\ell m}$, $\tilde f_{\ell m}$ and the phases $\delta_{\ell m}$, $\tilde\delta_{\ell m}$ are PN series with rational coefficients. Together with $\nu$ and $\Lambda$, which also have rational PN expansions, these are the non-trivial building blocks of the waveform.

\textbf{\textit{Exact coefficients from modular arithmetic}}---The PN coefficients of the building blocks are rational numbers, but they grow quickly with the order in the expansion. For example, Ref.~\cite{Cipriani:2026xmx} gives the amplitude of the $(2,2)$ mode for $\chi=0$ through 10PN, starting with
\begin{equation}
f_{22}=1-\frac{43}{21}x-\frac{536}{189}x^2+\frac{64601}{29106}x^3+\dots,
\end{equation}
and the coefficient of $x^{10}$ already has a 35-digit numerator and a 32-digit denominator. At 500PN, the coefficient of $x^{500}$ has a 36\,457-digit numerator and a 36\,217-digit denominator. Carrying and performing exact arithmetic with numbers of this size through the recurrences of the MST method, or that in \cite{Cipriani:2026xmx}, is costly.

We avoid this with a strategy that is standard in multiloop Feynman-integral calculations~\cite{vonManteuffel:2014ixa,Peraro:2016wsq,Peraro:2019svx}: we never handle the large rational numbers during the calculation. We pick a prime $p$ and replace every rational number $a/b$ by the integer $a\,b^{-1}\bmod p$. This replacement respects addition, subtraction, multiplication and division, so running the whole calculation with these integers gives every exact coefficient modulo $p$. We repeat the calculation for several thousand word-sized primes, combine the residues of each coefficient with the Chinese Remainder Theorem (CRT), and recover the fraction by rational reconstruction~\cite{Wang:1981}; a run at a prime not used in the reconstruction checks the result. Modulo $p$, every number fits in one machine word, and the large numbers appear only once, in the final reconstruction of each coefficient; the runs at different primes are independent and run in parallel. 

In this way we obtain $\nu$ from the MST three-term recurrence~\cite{Mano:1996vt}, , and the building blocks of \cref{eq:factorization} from the recurrences the recurrences of Ref.~\cite{Cipriani:2026xmx}, up to 500PN, as described in more detail in the Supplemental Material. For $\chi=0$, we verified the reconstructed coefficients through 50PN by direct calculation in rational arithmetic. The results for $\ell = m = 2,\ldots, 5$ and $\chi=0, 0.1, \ldots, 0.9$ are made available in the GitHub repository~\cite{500PNdata}. As a reference benchmark, the full calculation of the quadrupolar waveform to 500PN takes 4 hours on an AMD EPYC node with 48 cores and 128 GB of RAM.

\textbf{\textit{Renormalized angular momentum}}--- With such high-precision results in hand, let us first study the analytic structure of $\nu$. For a Schwarzschild black hole it depends only on $\ell$ and has a series expansion in the frequency $\epsilon=2M \omega$,
\begin{equation}
\nu=\ell+\sum_{k\ge1}\nu_{2k}\,\epsilon^{2k}.
\end{equation}
We computed this series through $\epsilon^{600}$ for $\ell=2,\cdots, 5$. At large order, its coefficients behave as
\begin{equation}\label{eq:nu-asym}
\begin{aligned}
\nu_k\simeq{}&C_\ell\Big[(2M\omega_1)^{-k}+(-2M\omega_1)^{-k}\Big]\,k^{-3/2}\\
&\times\left[1+\mathcal O(1/k)\right],
\end{aligned}
\end{equation}
with
\begin{equation}\label{eq:nu-asym-constants}
\begin{aligned}
\ell=2:\quad &M\omega_1=0.369879613661,\quad C_2=-0.184202994,\\
\ell=3:\quad &M\omega_1=0.535639952554,\quad C_3=-0.117610669.
\end{aligned}
\end{equation}
The geometric factor fixes the radius of convergence of the series to $M\omega_1$. The power $k^{-3/2}$ fixes the type of singularity: the nearest singularities, at $\pm M\omega_1$ on the real axis, are square-root branch points, near which
\begin{equation}\label{eq:nu-local}
\nu\simeq\ell-\frac12-2\sqrt\pi\,C_\ell\,u^{1/2},\qquad u\equiv1-\frac{M\omega}{M\omega_1}.
\end{equation}
At the branch point $\nu=\ell-\frac12$, so $2\nu$ is an integer. For real frequencies beyond it, $\nu$ is complex, with real part $\ell-\frac12$, as it is well known from the numerical solution of the MST condition~\cite{Mano:1996vt}.

The divergence of the series does not prevent us from evaluating $\nu$ beyond $M\omega_1$. Near the branch point, $\nu-\ell+\frac12$ contains only half-integer powers of $u$, so going once around it changes its sign, or:
\begin{equation}\label{eq:flip}
\nu\ \to\ 2\ell-1-\nu .
\end{equation}
The MST condition that determines $\nu$~\cite{Mano:1996vt} fixes it only up to shifts by an integer, which relabel the terms of the MST series, and up to $\nu\to-\nu-1$, which gives the second, independent MST solution; $\nu$ is the member of this family that equals $\ell$ at zero frequency. \Cref{eq:flip} combines the two operations, so going around the branch point exchanges the two MST solutions.

These operations leave $c\equiv\cos2\pi\nu$ invariant; indeed, $2c$ is the trace of the monodromy matrix of the radial Teukolsky equation around its irregular singular point at infinity~\cite{Nasipak:2024icb}. For $\ell=2$, the computed coefficients of $c$ in the small $\epsilon^{2}$ expansion fall like $(2\pi)^{2k}/\Gamma(2k+1)$, up to a slowly varying factor, consistent with $c$ being an entire function of frequency. We therefore obtain $\nu$ by summing the series of $c$ and inverting,
\begin{equation}\label{eq:nu-arccos}
\nu=n\pm\frac{1}{2\pi}\arccos c ,\qquad n\in\mathbb Z,
\end{equation}
where the integer and the sign are the freedom just described. On the real axis below $M\omega_1$, the renormalized angular momentum has $n=\ell$ and the minus sign, and we follow it continuously from there. Its other branch points, where $c=\pm1$, are mapped in the complex frequency plane in the Supplemental Material (\cref{fig:nu-plane}). The nearest branch points occur at the simple roots $c(\epsilon)=-1$ at $\epsilon=\pm2M\omega_1$: since $c'(\epsilon)\ne0$ there, inversion produces a square root.

\textbf{\textit{PN series as a power-logarithmic series}}---Next let us turn to the waveform. We first consider the case of Schwarzschild, with $\chi=0$. For the $(2,2)$ mode, the branch point of $\nu$ maps to
\begin{equation}\label{eq:xc}
x_c=\left(\frac{M\omega_1}{2}\right)^{2/3}=0.3246,
\end{equation}
and, since $\nu$ depends on $x$ only through $x^3$, also to $x_c\,e^{\pm2\pi i/3}$. This corresponds to the orbital radius $r=3.08M$, between the ISCO at $x=1/6$ and the light ring at $x=1/3$.

Using our high-PN calculation, we determined the radius of convergence and the type of singularity of every building block of the waveform from the large-order behaviour of their 500PN coefficients. All but one have radius of convergence $x_c$. Like $\nu$, the amplitude $f_{22}$ and the phase $\tilde\delta_{22}$ have square-root branch points there and stay finite. The factor $\Lambda$ has a weaker singularity, while the amplitude $\tilde f_{22}$ diverges as an inverse square root, as $1/(\nu-\frac32)$; the local expansions are given in the Supplemental Material. The exception is the phase $\delta_{22}$, whose series converges up to $|x|=0.4286$. This value equals $|M\omega/2|^{2/3}$ at the second branch point of $\nu$, $M\omega=0.5611\,i$. Each convergence-limiting singularity we identified coincides with a branch point of $\nu$.

The building blocks are ordinary power series in $\sqrt x$, so their radius of convergence locates a singularity. The waveform is different: its powers of $x$ with $\nu$-dependent exponents, in \cref{eq:H-def} and in $\Lambda$, are expanded in $\nu-\ell$, which brings in powers of $\log x$. Its PN series is therefore a power-logarithmic series, and for such a series the boundary of the domain of convergence does not necessarily pass through a singularity of the function. For example, $\log x/(x-1)=-\sum_{n\ge0}x^n\log x$ diverges for every $|x|>1$, although $\log x/(x-1)$ is regular at $x=1$. More details and examples are given in \cref{sec:S-powerlog} of the Supplemental Material.

The waveform itself is regular at $x_c$ nonetheless. We find that going around $x_c$ exchanges
\begin{equation}\label{eq:exchange-amplitude}
\begin{aligned}
&(2m\sqrt x)^{2\ell}\,\nu^P\,T_\nu\,f_{\ell m}e^{i\delta_{\ell m}}\\
&\hspace{1cm}\,{\leftrightarrow}\,(-1-\nu)^P\,T_{-\nu-1}\,\tilde f_{\ell m}e^{i\tilde\delta_{\ell m}},
\end{aligned}
\end{equation}
and
\begin{equation}\label{eq:exchange-lambda}
\begin{aligned}
&\frac{\Lambda}{(4M\omega)^{2\nu+1-2\ell}}\sin^3\pi(\nu-i\epsilon) \\ 
&\hspace{1cm}\,{\leftrightarrow}\,\frac{(4M\omega)^{2\nu+1-2\ell}}{\Lambda}\sin^3\pi(\nu+i\epsilon),
\end{aligned}
\end{equation}
The sine factors cancel poles of the reflected $\Gamma$ functions in $\Lambda$ and are exchanged under $\nu\to2\ell-1-\nu$.
Under \cref{eq:flip}, the power $(2m\sqrt x)^{\nu-\ell}$ in the first term of \cref{eq:factorization} becomes the power in the second term times $(2m\sqrt x)^{2\ell}$, the prefactor in \cref{eq:exchange-amplitude}. Thus analytic continuation once around $x_c$ exchanges the two summands in \cref{eq:H-def},
\begin{equation}\label{eq:H-exchange}
H_\nu\ \longleftrightarrow\ H_{-\nu-1}.
\end{equation}
Their sum, and hence the waveform in \cref{eq:factorization}, is unchanged. In particular, $x_c$ is not a branch point of the waveform.

The conventional PN expansion re-expands factors such as
$(2m\sqrt{x})^{\nu-\ell}$ and collects terms by PN order, producing a
power-logarithmic series whose coefficients are polynomials in $\log x$.
The exchange symmetry guarantees regularity of the exact waveform at
$x_c$, but does not guarantee convergence of this expansion beyond it.
From the large-order behavior of the 500PN coefficients, we find that
the PN series of $h_{22}$ diverges for $|x|>x_c$, in every direction of
the complex $x$ plane, although the waveform is regular at $x_c$ and
at $x_c\,e^{\pm2\pi i/3}$. Thus the branch points of $\nu$ limit the convergence
of the PN series without being singularities of the waveform itself.
This is possible because, unlike an ordinary Taylor series, a
power-logarithmic series can have a convergence boundary that does not
pass through a singularity of the function.
Section~\ref{sec:S-powerlog} of the Supplemental Material illustrates
this distinction.

\textbf{\textit{Resummation}}---To evaluate the waveform beyond $x_c$, we proceed as we did for $\nu$. There we summed the series of $c$, which converges beyond the first branch point of $\nu$, and then solved for $\nu$. For the waveform we follow a similar approach, in three steps:

\textit{Step 1: analytic building blocks.} Each side of \cref{eq:exchange-amplitude,eq:exchange-lambda} has a branch point at $x_c$, so we do not use their series. For the pair in \cref{eq:exchange-amplitude}, we take their sum and their difference,
\begin{equation}\label{eq:ab-def}
\begin{aligned}
a_1\equiv{}&\frac{\cosh2\pi\epsilon-\cos2\pi\nu}{2}\Big[(2m\sqrt x)^{2\ell}\,\nu^P\,T_\nu\,f_{\ell m}e^{i\delta_{\ell m}}\\
&\hspace{5.5em}+(-1-\nu)^P\,T_{-\nu-1}\,\tilde f_{\ell m}e^{i\tilde\delta_{\ell m}}\Big],\\
b_1\equiv{}&\frac{\cosh2\pi\epsilon-\cos2\pi\nu}{2\nu-2\ell+1}\Big[(2m\sqrt x)^{2\ell}\,\nu^P\,T_\nu\,f_{\ell m}e^{i\delta_{\ell m}}\\
&\hspace{5.5em}-(-1-\nu)^P\,T_{-\nu-1}\,\tilde f_{\ell m}e^{i\tilde\delta_{\ell m}}\Big],
\end{aligned}
\end{equation}
For the exchanged pair involving $\Lambda$, we define explicitly
\begin{equation}\label{eq:ab2-def}
\begin{aligned}
a_2\equiv{}&\frac12\Bigg[\frac{\Lambda\sin^3\pi(\nu-i\epsilon)}{(4M\omega)^{2\nu+1-2\ell}}\\
&\qquad+\frac{(4M\omega)^{2\nu+1-2\ell}\sin^3\pi(\nu+i\epsilon)}{\Lambda}\Bigg],\\
b_2\equiv{}&\frac{1}{2\nu-2\ell+1}\Bigg[\frac{\Lambda\sin^3\pi(\nu-i\epsilon)}{(4M\omega)^{2\nu+1-2\ell}}\\
&\qquad-\frac{(4M\omega)^{2\nu+1-2\ell}\sin^3\pi(\nu+i\epsilon)}{\Lambda}\Bigg].
\end{aligned}
\end{equation} Going around $x_c$ exchanges the two sides and changes the sign of $2\nu-2\ell+1$, so the four combinations do not change: they have no branch point at $x_c$. The factor $\cosh2\pi\epsilon-\cos2\pi\nu$ in $a_1$ and $b_1$, also unchanged by the exchange, removes the poles of the $\Gamma$ functions in $T_\nu$ and $T_{-1-\nu}$. None of the four contains a non-integer power of $x$, hence no $\log x$, and from the 500PN data we compute their series in $\sqrt x$. For the $(2,2)$ mode these converge up to $|x|=0.4286$, beyond the light ring.

\textit{Step 2: summing the series.} At a given $x$ we sum these four series.

\textit{Step 3: back-substitution.} We invert the sums and differences to recover the two amplitude factors and $\Lambda$:
\begin{equation}\label{eq:evaluate}
\begin{gathered}
(2m\sqrt x)^{2\ell}\,\nu^P\,T_\nu\,f_{\ell m}e^{i\delta_{\ell m}}=\frac{a_1+(\nu-\ell+\frac12)\,b_1}{\cosh2\pi\epsilon-\cos2\pi\nu},\\
(-1-\nu)^P\,T_{-\nu-1}\,\tilde f_{\ell m}e^{i\tilde\delta_{\ell m}}=\frac{a_1-(\nu-\ell+\frac12)\,b_1}{\cosh2\pi\epsilon-\cos2\pi\nu},\\
\Lambda=\frac{(4M\omega)^{2\nu+1-2\ell}}{\sin^3\pi(\nu-i\epsilon)}\Big[a_2+(\nu-\ell+\tfrac12)\,b_2\Big].
\end{gathered}
\end{equation}
We insert them into \cref{eq:factorization}, evaluating the $\nu$-dependent powers directly. Changing sheets exchanges the two contributions but leaves their sum unchanged.

\begin{figure*}[t]
\centering
\includegraphics[width=0.85\textwidth]{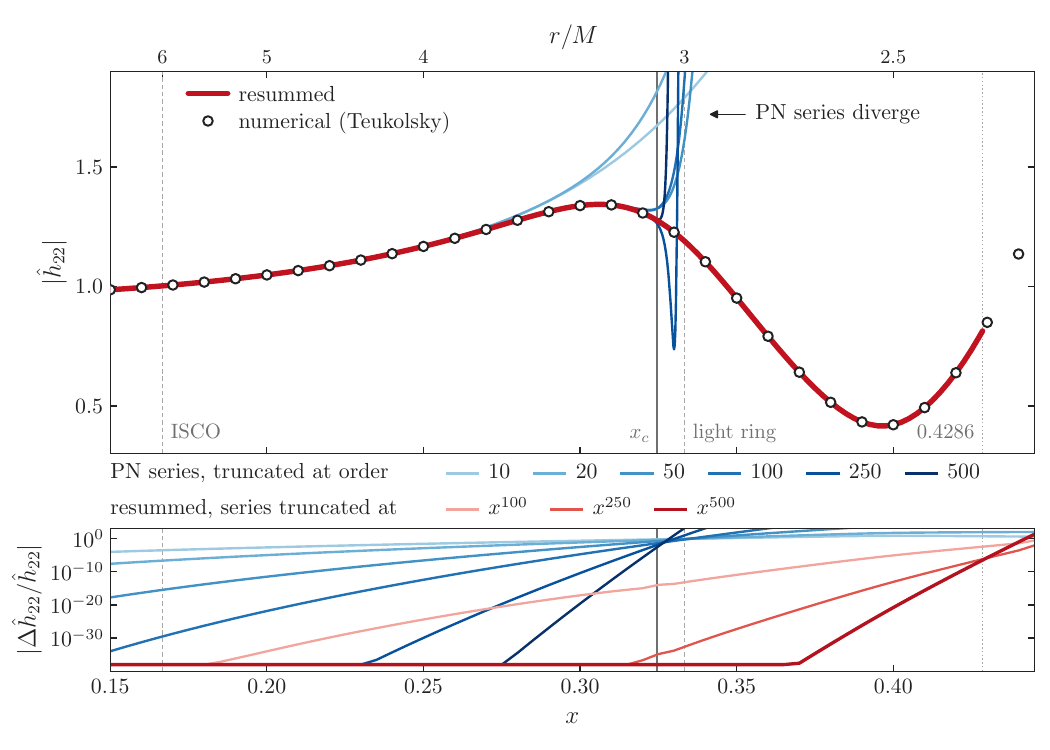}
\caption{The $(2,2)$ waveform of a test mass on a circular orbit in Schwarzschild. Upper panel: the PN series, truncated at orders 10, 20, 50, 100, 250 and 500 (blue, light to dark); the resummed waveform, i.e.\ \cref{eq:factorization} with the four series of \cref{eq:ab-def} (red); and a numerical solution of the Teukolsky equation (circles). Lower panel: relative difference from the numerical solution, for the same truncated PN series (blue) and for the resummed waveform with the four series truncated at $x^{100}$, $x^{250}$ and $x^{500}$ (red, light to dark). Relative differences below $10^{-38}$ are not shown because increasing the numerical matching radius by $25\%$ changes the reference waveform by $10^{-39}$, and we adopt a conservative cutoff. Vertical lines: the ISCO, $x_c$, the light ring, and $|x|=0.4286$, the value of $|x|$ at the second branch point of $\nu$. For $x>1/3$ there are no circular orbits, and the circles are the circular-orbit formula continued in the orbital radius.}
\label{fig:fake}
\end{figure*}

For the numerical comparisons we use $\hat h_{\ell m}\equiv h_{\ell m}/[h^{(N,0)}_{\ell m}\hat S^{(0)}]$. \Cref{fig:fake} compares the direct PN sum and the resummed waveform, obtained from the same 500PN data, with an independent numerical Teukolsky solution. The PN sum fails near $x_c$, while the resummed waveform passes smoothly through it and the light ring, agreeing with the numerical solution to better than $10^{-38}$ for $x\le0.365$. Evaluation on either sheet of $\nu$ gives the same result.

Coefficient estimates confirm that the exchange-invariant combinations converge beyond $x_c$. The PN divergence is inherited from the individual building blocks, not from the waveform. The same cancellation occurs for $\ell=3$, where the resummed series also converge beyond the light ring (see the Supplemental Material).

\begin{figure*}[t]
\centering
\includegraphics[width=0.85\textwidth]{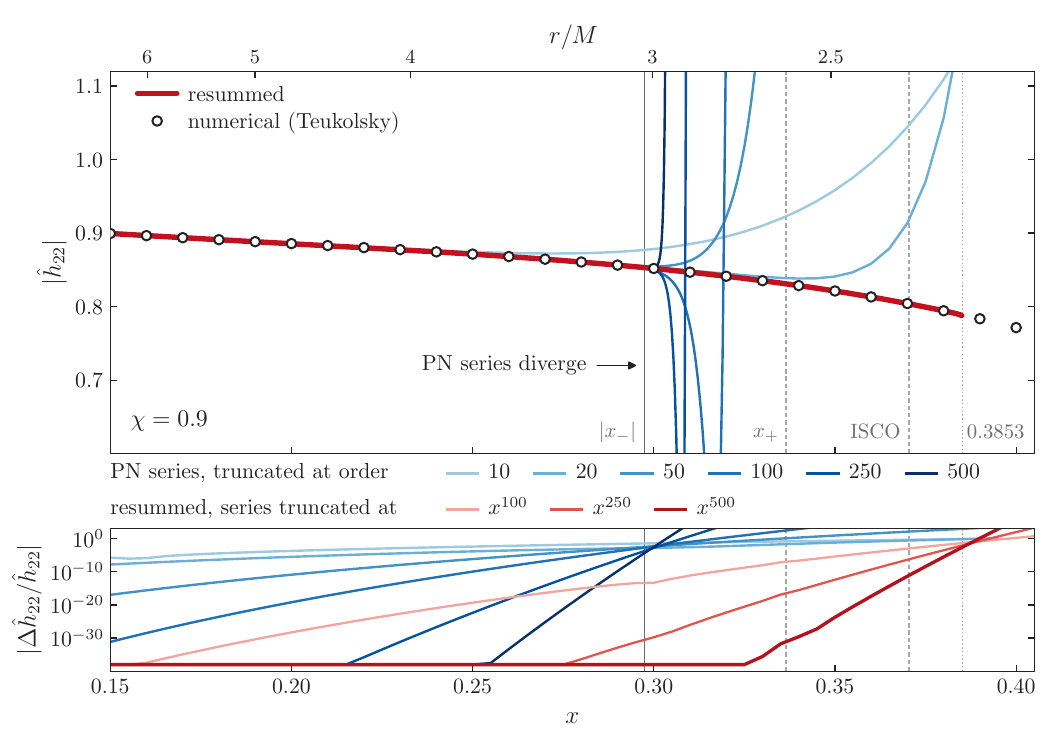}
\caption{Same as \cref{fig:fake} for the $(2,2)$ mode of a prograde circular orbit around a Kerr black hole with $\chi=0.9$. For comparison with the Schwarzschild result, relative differences below $10^{-38}$ are not shown; the Kerr numerical reference is more precise. Vertical lines: $|x_-|=0.2975$, beyond which the PN series diverges, the branch point $x_+=0.3365$ of $\nu$ on the real axis, the ISCO, and $|x|=0.3853$, the value of $|x|$ at the first branch point of $\nu$ at which $\nu\neq\frac32$.}
\label{fig:kerr-fake}
\end{figure*}

\textbf{\textit{Kerr black holes}}---We repeated the calculation for $\chi=0.1,0.2,\dots,0.9$, with $\nu$ through $\epsilon^{560}$ and the waveform through 500PN for $\ell=m=2,\dots,5$. A spinning black hole distinguishes waves that co-rotate and counter-rotate with it, so $\nu$ is no longer even in the frequency: its series contains all powers of $\epsilon$ from the second on, and the coefficient of $\epsilon^k$ is a polynomial in $\chi$ of degree $k-2$. At large,
\begin{equation}\label{eq:nu-asym-kerr}
\begin{aligned}
\nu_k\simeq{}&\Big[C_-\,(2M\omega_-)^{-k}+C_+\,(2M\omega_+)^{-k}\Big]\,k^{-3/2}\\
&\times\left[1+\mathcal O(1/k)\right].
\end{aligned}
\end{equation}
Here the mode- and spin-dependent amplitudes are
\begin{equation}\label{eq:nu-asym-kerr-constants}
C_\pm=-\frac{1}{2\pi^{3/2}}\sqrt{-\frac{\epsilon_\pm\,c'(\epsilon_\pm)}{2}},\qquad
\epsilon_\pm=2M\omega_\pm,
\end{equation}
where $c=\cos2\pi\nu$ and the prime denotes differentiation with respect to $\epsilon$. Their derivation and numerical values are given in \cref{eq:S-Cpm,tab:S-kerr} of the Supplemental Material. The two branch points $\pm M\omega_1$ of \cref{eq:nu-asym} therefore split. Both stay square-root branch points on the real axis, where $\nu=\ell-\frac12$. The one at negative frequency, $M\omega_-$, moves toward the origin as the spin grows, while the one at positive frequency, $M\omega_+$, stays farther out. The radius of convergence of the series of $\nu$ is therefore $|M\omega_-|$: it is set by waves that counter-rotate with the black hole.

\begin{table}[t]
\caption{Radius of convergence $|x_-|$ of the PN series of the building blocks for $\ell=m=2$ and $3$, the branch point $x_+$ of $\nu$ on the real axis for $\ell=m=2$, and the prograde ISCO. At $\chi=0$, $|x_-|=x_+=x_c$.}
\label{tab:kerr-x}
\begin{ruledtabular}
\begin{tabular}{ccccc}
 & \multicolumn{2}{c}{$\ell=2$} & $\ell=3$ & \\
$\chi$ & $|x_-|$ & $x_+$ & $|x_-|$ & $x_{\rm ISCO}$ \\ \hline
$0$ & $0.3246$ & $0.3246$ & $0.3171$ & $0.1667$ \\
$0.1$ & $0.3204$ & $0.3291$ & $0.3127$ & $0.1755$ \\
$0.2$ & $0.3167$ & $0.3340$ & $0.3086$ & $0.1856$ \\
$0.3$ & $0.3132$ & $0.3388$ & $0.3047$ & $0.1973$ \\
$0.4$ & $0.3100$ & $0.3430$ & $0.3010$ & $0.2111$ \\
$0.5$ & $0.3071$ & $0.3454$ & $0.2975$ & $0.2276$ \\
$0.6$ & $0.3044$ & $0.3455$ & $0.2942$ & $0.2481$ \\
$0.7$ & $0.3019$ & $0.3435$ & $0.2911$ & $0.2746$ \\
$0.8$ & $0.2996$ & $0.3403$ & $0.2881$ & $0.3114$ \\
$0.9$ & $0.2975$ & $0.3365$ & $0.2853$ & $0.3704$ \\
\end{tabular}
\end{ruledtabular}
\end{table}

For the $\ell=m$ modes, the negative-frequency branch point maps to a pair of complex points in the $x$ plane, at distance $|x_-|=(|M\omega_-|/\ell)^{2/3}$ from the origin, and the positive-frequency one to the real point $x_+=(M\omega_+/\ell)^{2/3}$. The PN series of $\nu$ thus converges only for $|x|<|x_-|$, although its first singularity on the real axis lies farther out, at $x_+$ (\cref{tab:kerr-x}).%
\footnote{For $\ell=2$ and $\chi\ge0.4$, the counter-rotating quasinormal mode, a pole of the factors $1/(1-\Lambda^{\pm1})$ in \cref{eq:factorization}, lies inside the circle $|x|=|x_-|$, off the real axis. It is a singularity of the waveform, but it does not set a radius of convergence, because the PN series of $h_{\ell m}$ is a power-logarithmic series whose domain of convergence is not a disk. For $\chi=0.9$ the mode lies at $|x|=0.2886$; the boundary of the domain passes through it for complex $x$, while on the real axis the series converges up to $|x_-|=0.2975$ (\cref{sec:S-powerlog} of the Supplemental Material).}

For all nine spins and $\ell=2,3$, the PN series of the amplitudes and phases converge exactly up to $|x_-|$. The only exception is again $\delta_{22}$, which converges further out. As the spin grows, $|x_-|$ decreases, while the prograde ISCO moves to larger $x$. The two cross at $\chi\approx0.77$ for $\ell=2$ and $\chi\approx0.75$ for $\ell=3$: around more rapidly spinning black holes, the PN series of the building blocks diverge before the orbit reaches the ISCO.

As in Schwarzschild, the waveform itself is regular at the branch points of $\nu$. Its PN series diverges beyond $|x_-|$ nonetheless: for a power-logarithmic series, the onset of divergence need not locate a singularity of the function. Going around $M\omega_-$ or $M\omega_+$ acts on $\nu$ as in \cref{eq:flip}, and \cref{eq:exchange-amplitude} still holds, with $2m\sqrt x$ replaced by the base of the powers in \cref{eq:H-def}. For all nine spins with $\ell=2$, and for $\chi=0.1,0.3,\dots,0.9$ with $\ell=3$, the PN series of each side has the radius of convergence of the building blocks. The series of their sum, and of their difference divided by $\nu-\ell+\frac12$, converge further, up to the first branch point of $\nu$ at which $\nu\neq\ell-\frac12$; the radii estimated from the coefficients agree with its position to about $1\%$ in $\sqrt x$. The resulting convergence domain extends beyond the ISCO for every spin studied at $\ell=2$, and at $\ell=3$ except for $\chi=0.9$, where it falls just short.

For resumming the Kerr multipoles, replace $2m\sqrt{x}$ in the amplitude combinations of \cref{eq:ab-def} by $2\omega r_0=2m\sqrt{x}(1-\chi x^{3/2})^{2/3}$. For the $\Lambda$ combinations in \cref{eq:ab2-def}, set $\hat\Lambda=\Lambda/(4\kappa M\omega)^{2\nu+1-2\ell}$, with $\kappa=\sqrt{1-\chi^2}$. In Kerr we regularize the exchanged pair $\hat\Lambda$ and $1/\hat\Lambda$ with the common factor $\sin^2(2\pi\nu)$ rather than the two Schwarzschild factors $\sin^3\pi(\nu\mp i\epsilon)$. This choice cancels the double poles of the $\Gamma$ functions in $\Lambda$, given in \cref{eq:wf-Lambda} of the Supplemental Material, and is unchanged by the sheet exchange. In \cref{eq:evaluate} we undo the same regularization to recover $\Lambda$.

\Cref{fig:kerr-fake} illustrates the resummation for $\chi=0.9$. The PN series diverges beyond $|x_-|$, before reaching the real-axis branch point $x_+$. The resummed waveform passes smoothly through $x_+$ and the ISCO. It agrees with an independent numerical solution of the Teukolsky equation to better than $10^{-38}$ for $0.15\le x\le0.325$, and to $8\times10^{-12}$ at the ISCO, the largest difference up to the ISCO. A pole limits the Taylor series of the combinations involving $\Lambda$ before the ISCO; we evaluate these combinations with Pad\'e approximants.

\textbf{\textit{Conclusions}}---We have computed the waveform of a test mass on a circular orbit around a Kerr black hole to 500PN, an order of magnitude beyond the state of the art, and used it to understand the convergence of the PN expansion. We found that the convergence of the PN series is limited by the nearest branch point of the renormalized angular momentum $\nu$, around which the two MST solutions are exchanged. The waveform itself is regular there: the PN series is a power-logarithmic series, and such a series can stop converging where the function it represents has no singularity. Expanding only combinations that are invariant under the exchange allowed us to obtain series that converge beyond it, through the light ring for a Schwarzschild black hole and all the way to the ISCO for Kerr. The resummed series are limited in turn by the next branch point of $\nu$, at which $\nu\neq\ell-\frac12$. It would be interesting to extend the construction beyond this point, and to apply it to more general orbits. 

More generally, the finite-field methods introduced here, which enabled the leap in precision, should also be useful in other problems in black-hole perturbation theory and gravitational self-force calculations. For instance, with the high-order $\nu$ and $\Lambda$ computed here, plus one extra ingredient, we have computed scattering phase shifts up to 500th order in the low-frequency (a.k.a. post-Minkowskian) expansion. We also expect that these methods will allow us to extend the reach of analytic methods for extreme-mass-ratio inspirals towards the strong-field regime.

 \textbf{\textit{Acknowledgments}}---
We thank Alessandra Buonanno, Donato Bini, Thibault Damour, 
Nami Nishimura, and Davide Usseglio for useful discussions. 
The work of J.P.-M. is supported by the European Research
Council (ERC) under the European Union’s Horizon 2020 research and innovation programme, grant agreement ERC-StG-101221094 GravitaS. Assistance on many details was provided by various AI models.

\bibliography{ref}


 
\clearpage
 
 
\begin{widetext}
 
\begin{center}
\textbf{Supplemental Material for ``Priming black-hole perturbations for the strong field''}
\end{center}
 
\makeatletter
\setcounter{table}{0}
\renewcommand{\thetable}{S\arabic{table}}
\setcounter{figure}{0}
\renewcommand{\thefigure}{S\arabic{figure}}
\setcounter{equation}{0}
\renewcommand{\theequation}{S\arabic{equation}}
\renewcommand{\c@secnumdepth}{0}
\makeatother
 
\tableofcontents
 
\section{Relation to the factorization of Cipriani \emph{et al.}}
We show how the Schwarzschild waveform factorization of Cipriani et al.~\cite{Cipriani:2026xmx} reduces to \cref{eq:factorization}. We use $M\omega=m\,x^{3/2}$, $\epsilon=2M\omega$ and $T_\nu$ of \cref{eq:T}. The factors $\nu^P$ and $(-\nu-1)^P$ in \cref{eq:H-def} distinguish the two parities: $P=0$ for even $\ell+m$ and $P=1$ for odd $\ell+m$.

In the notation of Cipriani et al.~\cite{Cipriani:2026xmx}, their factorized waveform, Eq.~(98) of that reference, reads
\begin{equation}
\hat h_{\ell m}^{(P)}
= \hat S^{(P)} T_{\ell m} z_{\ell m}
  \left[1+\tilde T_{\ell m}
  \left(-\frac{\ell+1}{\ell}\right)^P \tilde z_{\ell m}\right],
\end{equation}
where $\hat h_{\ell m}^{(P)}=h_{\ell m}/h_{\ell m}^{(N,P)}$ uses their Newtonian normalization, and we denote their parity index by $P$ to distinguish it from the frequency $\epsilon=2M\omega$. In their odd-parity source, $\hat S^{(1)}=\sqrt{x}\,p_\varphi^{\rm circ}$ is the Newton-normalized angular momentum.
The relation between the building blocks in that convention (left) and ours (right) is
\begin{equation}
\begin{aligned}
z_{\ell m}
&= \left(\frac{\nu}{\ell}\right)^P f_{\ell m}e^{i\delta_{\ell m}},\\
z_{\ell m}\tilde z_{\ell m}
&= \left(\frac{\nu+1}{\ell+1}\right)^P
   \tilde f_{\ell m}e^{i\tilde\delta_{\ell m}},\\
\big[h^{(N,1)}_{\ell m}\big]_{\rm ref} &= \ell\,h^{(N,1)}_{\ell m}.
\end{aligned}
\end{equation}
The tail factors in Eqs.~(101)--(108) of Ref.~\cite{Cipriani:2026xmx} give, using $2x/(4M\omega)=1/(2m\sqrt x)$,
\ie\label{eq:S-tails}
T_{\ell m}&=\frac{\Gamma(2\ell+2)}{\Gamma(\ell-1)}\,\frac{(2m\sqrt x)^{\nu-\ell}(4M\omega)^{2iM\omega}\,T_\nu}{1-\Lambda},\qquad
\tilde T_{\ell m}=-\Lambda\,(2m\sqrt x)^{-2\nu-1}\,e^{i\pi(\nu+\frac12)}\,\frac{\Gamma(2\nu+2)\,\Gamma(-2-\nu-i\epsilon)}{\Gamma(-2\nu)\,\Gamma(\nu-1-i\epsilon)},\\
\Lambda&=\lambda^{\rm NS}_{\rm inst}\,(4M\omega)^{2\nu+1}\,e^{-i\pi(\nu+\frac12)}\,\frac{\Gamma(-2\nu)^2\,\Gamma(\nu+3-i\epsilon)\,\Gamma(\nu+1-i\epsilon)\,\Gamma(\nu-1-i\epsilon)}{\Gamma(2\nu+2)^2\,\Gamma(2-\nu-i\epsilon)\,\Gamma(-\nu-i\epsilon)\,\Gamma(-2-\nu-i\epsilon)} .
\fe
Using
\begin{equation}
T_{-\nu-1}=e^{\pi\epsilon/2+i\pi(\nu+1+\ell)/2}
\frac{\Gamma(-\nu-2-i\epsilon)}{\Gamma(-2\nu)},
\end{equation}
we obtain
\ie\label{eq:S-identity}
(2m\sqrt x)^{\nu-\ell}\,T_\nu\,\tilde T_{\ell m}=-\Lambda\,(2m\sqrt x)^{-\nu-1-\ell}\,T_{-\nu-1}.
\fe
With $-\Lambda/(1-\Lambda)=1/(1-\Lambda^{-1})$, \cref{eq:S-identity} turns the form of Ref.~\cite{Cipriani:2026xmx} into \cref{eq:factorization} exactly.

Cipriani et al.~\cite{Cipriani:2026xmx} separate their complex remainders into amplitudes and phases in their Eqs.~(112) and (113):
\begin{equation}
z_{\ell m}=(\rho_{\ell m})^\ell e^{i\delta_{\ell m}},
\qquad
\tilde z_{\ell m}=\tilde f_{\ell m}e^{i\tilde\delta_{\ell m}}.
\end{equation}
Damour, Iyer and Nagar~\cite{Damour:2008gu} introduced the $\ell$th root because the 1PN coefficient of the amplitude grows with $\ell$. If the amplitude starts as $1-\ell c x$, its root starts as $1-cx$. Expanding the root to 1PN and then taking its $\ell$th power gives $(1-cx)^\ell$, which can approximate the amplitude well even when $\ell c x$ is too large for the linear approximation $1-\ell c x$ to be accurate.

At high PN order the nearest singularity determines the convergence rate. Suppose $\rho_{\ell m}$ has a square-root branch point at $x_c$ with finite nonzero value $A$. Writing $u=1-x/x_c$, we have
\begin{equation}
\rho_{\ell m}=A+B\sqrt{u}+\mathcal O(u),\qquad
(\rho_{\ell m})^\ell=A^\ell+\ell A^{\ell-1}B\sqrt{u}+\mathcal O(u).
\end{equation}
The coefficient of $\sqrt{u}$ changes, but the branch point and its exponent do not. When this singularity sets the convergence radius, the root gives no faster decay of the high-order PN terms. We therefore work directly with the amplitude $f_{\ell m}$.

{\section{Power-logarithmic series}\label{sec:S-powerlog}
This section explains in which sense the PN series converges. Its main points are the following.
\begin{enumerate}
\item[(i)] The PN expansion is not a power series. It is a power-logarithmic series, and several familiar properties of power series do not hold for it. In particular, the boundary of the domain of convergence does not necessarily pass through a singularity of the function.
\item[(ii)] The waveform itself, before any expansion, is regular at $x_c$. It is singular at the quasinormal modes.
\item[(iii)] The PN series of the waveform nevertheless diverges for $|x|>x_c$, in every direction of the complex $x$ plane.
\item[(iv)] In some directions it diverges even earlier, at $|x|<x_c$.
\end{enumerate}}

{\emph{(i) The PN expansion is not a power series.} Because of the logarithms, the PN expansion of $h_{\ell m}$ is not a power series but a power-logarithmic series,
\begin{equation}\label{eq:S-powerlog}
h_{\ell m}\simeq\sum_{n}P_n(\log x)\,x^{n/2},
\end{equation}
where the $P_n$ are polynomials. Series of this kind, also called Dulac series, arise as asymptotic expansions in the theory of limit cycles~\cite{Ilyashenko:1991} and as formal solutions of algebraic differential equations~\cite{Gontsov:2019,Gontsov:2021}. We say that \cref{eq:S-powerlog} converges at $x$ if its truncations at increasing order, evaluated at that $x$, converge; for complex $x$, $\log x=\log|x|+i\arg x$. At a given $x$ the logarithm is a number $L$, and the truncations are the partial sums of the power series
\begin{equation}
\sum_n P_n(L)\,y^{n/2},
\end{equation}
evaluated at $y=x$. The series therefore converges at $x$ if $|x|$ lies within the radius of convergence of this power series at $L=\log x$, and diverges if it lies beyond. Convergence proofs for such series likewise treat $\log x$ as an independent variable~\cite{Gontsov:2019}.}

{Three familiar properties of power series do not carry over to such a series. A power series converges in a disk. The circle that bounds this disk passes through a singularity of its sum. The radius of the disk is therefore the distance from the origin to the nearest singularity of the sum. None of these holds for a power-logarithmic series: its domain of convergence need not be a disk, and the boundary of that domain need not pass through a singularity of its sum. The simplest example is
\begin{equation}\label{eq:S-pl-simple}
F(x)=\frac{\log x}{x-1}=-\sum_{n\ge0}x^n\log x .
\end{equation}
At fixed $L$ the series sums to $L/(y-1)$, which has a pole at $y=1$ for every $L\neq0$. \Cref{eq:S-pl-simple} therefore converges for $|x|<1$ and diverges for $|x|>1$, in every direction. Yet $x=1$ is a removable singularity of $F$, where $F=1-\frac12(x-1)+\frac13(x-1)^2-\dots$: the residue $L$ of the pole vanishes at $x=1$, where $L=\log x=0$. At $x=1$ itself every term of the series vanishes, and the truncations converge to $0$ rather than to $F(1)=1$. On the other sheets of the logarithm, $\log 1=2\pi ik$ and $x=1$ is a pole of $F$.}

{The waveform cancels the singularity of its PN series in a different way, by the exchange of two terms. A second example has this structure:
\begin{equation}\label{eq:toy}
h(x)=x^{\nu}+x^{-\nu},\qquad \nu=\sqrt{1-x}.
\end{equation}
Here $\nu$ plays the role of the renormalized angular momentum, with a square-root branch point at $x=1$, and the two terms that of $H_\nu$ and $H_{-\nu-1}$ in \cref{eq:factorization}: going around $x=1$ sends $\nu\to-\nu$ and exchanges them. Their sum,
\begin{equation}
h=2\cosh(\nu\log x)=2\sum_{k\ge0}\frac{(1-x)^k\log^{2k}x}{(2k)!},
\end{equation}
depends on $\nu$ only through $\nu^2=1-x$, and is analytic for all $x\neq0$, on every sheet of the logarithm. Writing $x^{\pm\nu}=x^{\pm1}e^{\pm(\nu-1)\log x}$ and expanding in $\nu-1=-\frac x2-\frac{x^2}8-\dots$ gives the analog of the PN series,
\begin{equation}\label{eq:toy-series}
h=\frac1x+\frac12\log x+\Big(1+\frac18\log x+\frac18\log^2x\Big)x+\Big(-\frac{7}{16}\log x+\frac{1}{16}\log^2x+\frac{1}{48}\log^3x\Big)x^2+\dots\equiv\sum_{n\ge-1}P_n(\log x)\,x^n .
\end{equation}
At a given $x$, the truncations of \cref{eq:toy-series} are the partial sums, at $y=x$, of a power series in $y$, which can be summed:
\begin{equation}\label{eq:toy-fixedL}
\sum_{n\ge-1}P_n(\log x)\,y^n=\frac yx\,x^{\sqrt{1-y}}+\frac xy\,x^{-\sqrt{1-y}} .
\end{equation}
At $y=x$ the right-hand side is $h(x)$. As a function of $y$ it has a square-root branch point at $y=1$: going around it exchanges $x^{\sqrt{1-y}}$ and $x^{-\sqrt{1-y}}$ but not their prefactors, which are equal at $y=x$ but not for general $y$. The radius of convergence of the power series is therefore one, with
\begin{equation}\label{eq:toy-large}
P_n(\log x)\simeq\frac{(x-1/x)\log x}{2\sqrt\pi}\,n^{-3/2},\qquad n\to\infty.
\end{equation}
\Cref{eq:toy-series} thus converges for $|x|<1$ and diverges for $|x|>1$, for every $\arg x$ and on every sheet of the logarithm, as shown in \cref{fig:log-toy}(a,b), although $h$ has no singularity at $|x|=1$. The divergence is avoided by not expanding in $\nu-1$: in $h=2\cosh(\nu\log x)$ with $\nu^2=1-x$, the logarithm is kept and the only function expanded has no branch point. For the waveform, $\cos2\pi\nu$ and the four combinations of \cref{eq:ab-def} play this role.}

\begin{figure}[h]

\centering
\IfFileExists{figures/log_series_toy.pdf}{\includegraphics[width=0.7\textwidth]{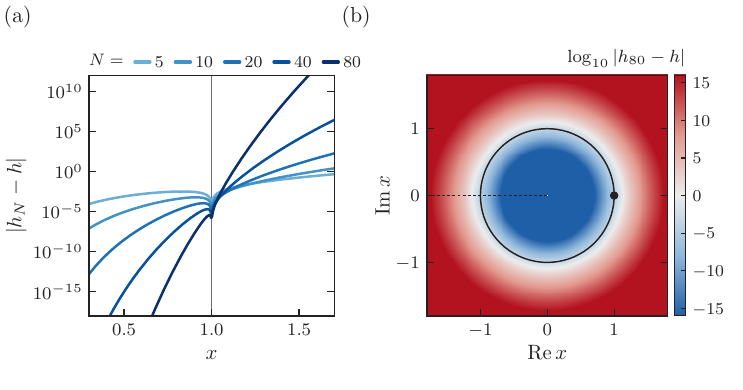}}{\fbox{\texttt{\detokenize{figures/log_series_toy.pdf}} to be uploaded}}
\caption{The example of \cref{eq:toy}. (a) Error of the truncation $h_N$ of \cref{eq:toy-series} at order $x^N$, for real $x$. All truncations are exact at $x=1$, where $\log x=0$. (b) Error of $h_{80}$ in the complex $x$ plane, with the cut of $\log x$ along the negative real axis (dashed); values are clipped at $10^{\pm16}$. The circle is $|x|=1$ and the dot is the branch point of $\nu$.}
\label{fig:log-toy}
\end{figure}

{We now turn to the waveform, taking the $(2,2)$ mode at $\chi=0$. \Cref{fig:pl-wave} shows the complex $x$ plane.}

{\emph{(ii) The waveform is regular at $x_c$.} This statement concerns the waveform itself, before any expansion. Like \cref{eq:toy}, it is the sum of two terms, and each contains a power of $x$ whose exponent is set by $\nu$:
\begin{equation}\label{eq:pl-two}
h_{\ell m}\propto H_\nu+H_{-\nu-1},\qquad H_\nu\propto x^{(\nu-\ell)/2},\qquad H_{-\nu-1}\propto x^{-(\nu+1+\ell)/2}.
\end{equation}
Each term has a square-root branch point at $x_c$, where $\nu$ has one. Going around $x_c$ exchanges the two terms, so that their sum is regular there. The same holds at the complex points $x_c\,e^{\pm2\pi i/3}$. The numerical solution of the Teukolsky equation, which involves no expansion, confirms this: it is smooth across $x_c$ (\cref{fig:fake}). Where the waveform is singular is at the quasinormal modes. The least-damped ones are its singularities closest to the origin, and they lie outside the circle $|x|=x_c$; they are marked by crosses in \cref{fig:pl-wave}(a).}

\begin{figure}[!ht]

\centering
\IfFileExists{figures/log_series_waveform.pdf}{\includegraphics[width=\textwidth]{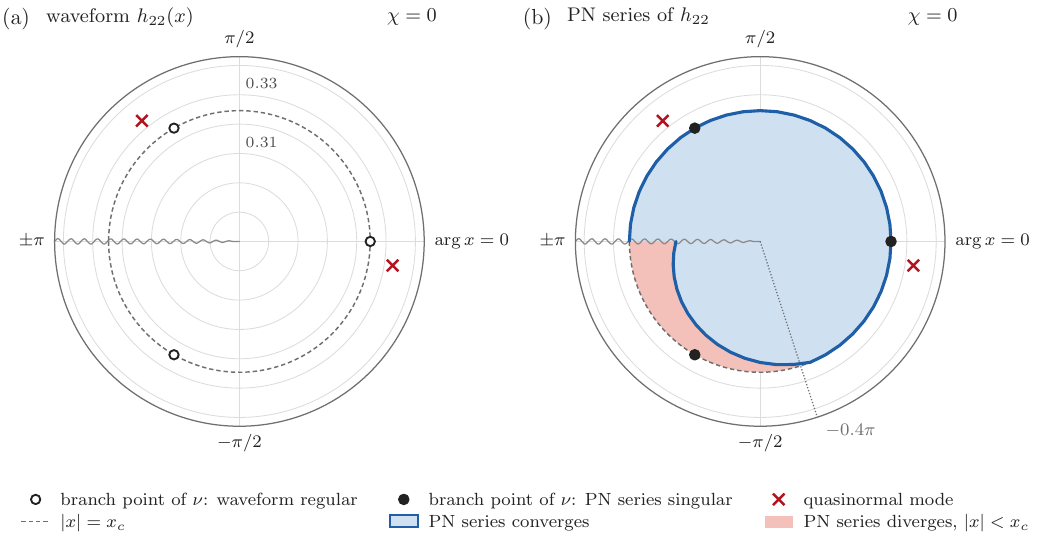}}{\fbox{\texttt{\detokenize{figures/log_series_waveform.pdf}} to be uploaded}}
\caption{The $(2,2)$ waveform for $\chi=0$ and its PN series in the complex $x$ plane. The radial scale is expanded: the centre of each panel is $|x|=0.28$, not the origin, and the rings are spaced by $0.01$. The wavy line is the cut of $\log x$. (a) Singularities of the waveform. (b) Domain of convergence of the PN series, as determined from the 500PN coefficients. The dotted line marks $\arg x=-0.4\pi$.}
\label{fig:pl-wave}
\end{figure}

{\emph{(iii) The PN series diverges beyond $x_c$ in every direction.} The PN series expands the powers of $x$ in \cref{eq:pl-two} in logarithms,
\begin{equation}\label{eq:pl-expand}
x^{(\nu-\ell)/2}=1+\frac{\nu-\ell}2\log x+\frac12\Big(\frac{\nu-\ell}2\Big)^2\log^2x+\dots,
\end{equation}
and then expands $\nu-\ell$ in powers of $x$. This is how we obtained \cref{eq:toy-series} in the example, and the consequence is the same. At a given $x$, the truncations are the partial sums of a power series. The sum of this power series is not the waveform. As in \cref{eq:toy-fixedL}, its two terms are no longer exchanged around $x_c$, and the branch points of $\nu$ are singularities. The PN series therefore diverges for $|x|>x_c$, whatever the direction of $x$ in the complex plane, although the waveform is regular at $x_c$. In \cref{fig:pl-wave}(b), the blue region, where the PN series converges, nowhere extends beyond the dashed circle.}

\begin{figure}[!th]

\centering
\IfFileExists{figures/log_series_waveform_kerr.pdf}{\includegraphics[width=\textwidth]{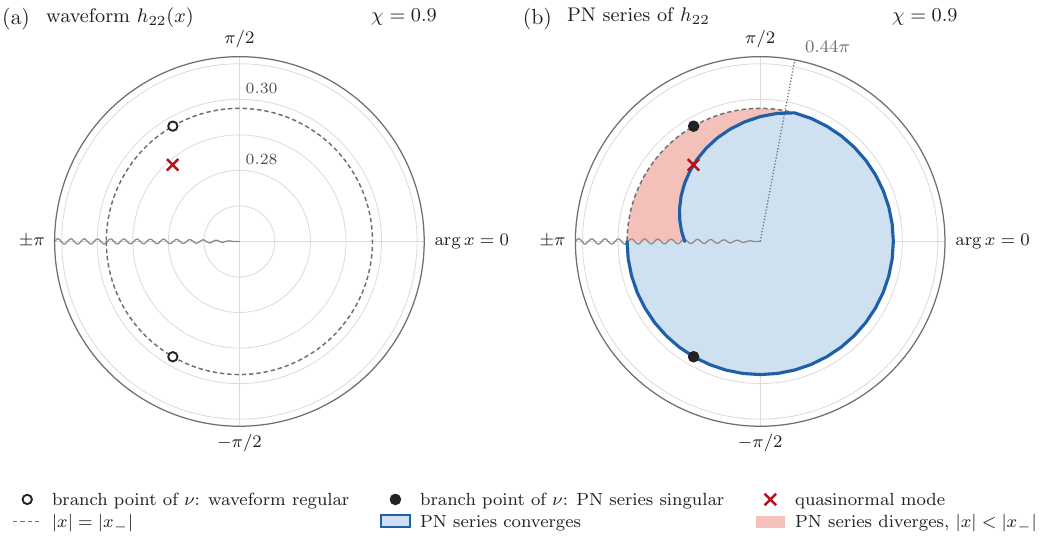}}{\fbox{\texttt{\detokenize{figures/log_series_waveform_kerr.pdf}} to be uploaded}}
\caption{Same as \cref{fig:pl-wave} for $\chi=0.9$. The centre of each panel is $|x|=0.26$. Only the two branch points of $\nu$ at negative frequency lie in the range shown. The counter-rotating quasinormal mode lies inside the circle $|x|=|x_-|$, and the boundary of the domain of convergence of the PN series passes through it. The dotted line marks $\arg x=0.44\pi$.}
\label{fig:pl-kerr}
\end{figure}

{\emph{(iv) In some directions it diverges earlier.} The waveform has one feature that the example lacks. The two terms of \cref{eq:factorization} are divided by $1-\Lambda$ and $1-\Lambda^{-1}$, and $\Lambda$ also contains a non-integer power of $x$. The power series that gives the truncations at $x$ therefore has poles as well. Their positions depend on
\begin{equation}\label{eq:pl-arg}
\log x=\log|x|+i\arg x,
\end{equation}
and hence on the direction of $x$ in the complex plane. This is why the convergence of the PN series depends on $\arg x$. For $\arg x>-0.4\pi$, which includes the positive real axis, the poles lie outside the circle when $|x|$ approaches $x_c$, and the PN series converges for all $|x|<x_c$. For $-\pi\le\arg x<-0.4\pi$ they lie inside it, and the PN series converges only up to a smaller $|x|$, which decreases from $x_c$ at $\arg x=-0.4\pi$ to $0.309$ at $\arg x=-\pi$. This is the red region of \cref{fig:pl-wave}(b). A pole of the power series at $x$ is a singularity of the waveform only if it lies at $x$ itself; this is the case at the quasinormal modes. None of the three properties of power series listed under (i) thus holds for the PN series. Its domain of convergence is not a disk, the boundary of this domain does not pass through a singularity of the waveform, and it lies closer to the origin than the nearest singularity of the waveform.}

{\emph{The case $\chi=0.9$.} \Cref{fig:pl-kerr} repeats the analysis for $\chi=0.9$. The branch points of $\nu$ closest to the origin are now those at negative frequency. They lie at $|x|=|x_-|=0.2975$ and $\arg x=\pm2\pi/3$. The waveform is regular there, as in (ii), and the PN series diverges for $|x|>|x_-|$ in every direction, as in (iii). What changes is the position of the quasinormal modes. The counter-rotating mode, with $M\omega=-0.2972-0.0883\,i$, lies inside the circle $|x|=|x_-|$, at
\begin{equation}\label{eq:pl-qnm}
|x|=0.2886,\qquad \arg x=0.728\,\pi .
\end{equation}
For this spin, a singularity of the waveform is thus closer to the origin than the branch points of $\nu$. The power series that gives the truncations at this point has a pole at the point itself. We located the mode in this way from the 500PN coefficients, and its frequency agrees to six digits with the one obtained by Leaver's method~\cite{Stein:2019mop}. For $\arg x>0.44\pi$ the PN series diverges before $|x|$ reaches $|x_-|$, and the boundary of its domain of convergence passes through the quasinormal mode, as can be seen in \cref{fig:pl-kerr}(b); it reaches $|x|=0.281$ at $\arg x=\pi$. On the positive real axis nothing changes: the PN series converges for $x<|x_-|$ and diverges for $x>|x_-|$.}

\section{Review of the BHPT solution}
Here we review the MST recurrence that determines $\nu$ \cite{Mano:1996vt,Sasaki:2003xr}, the two radial solutions using the methods of Ref.~\cite{Cipriani:2026xmx}, and their contributions to the waveform of a particle on a circular orbit. In this section and the next, we focus on modes with even $\ell+m$, for which $P=0$ in \cref{eq:H-def}.

\subsection{Recurrence and angular eigenvalue}
We work in units with $M=1$ and use the notation
\ie
\chi=\frac aM,\qquad s=-2,\qquad v=\Omega^{1/3},\qquad \omega=m\Omega,\qquad \epsilon=2\omega=2mv^3,\qquad \kappa^2=1-\chi^2 .
\fe
The renormalized angular momentum $\nu$ is defined by the MST three-term recurrence~\cite{Mano:1996vt}
\ie\label{eq:nu-rec}
\alpha_n a_{n+1}+\beta_n a_n+\gamma_n a_{n-1}=0,\qquad n\in\mathbb Z ,
\fe
as the value for which \cref{eq:nu-rec} admits a solution that is minimal both as $n\to+\infty$ and as $n\to-\infty$, that is, a solution with~\cite{Sasaki:2003xr}
\begin{equation}\label{eq:nu-minimal}
\lim_{n\to+\infty}n\,\frac{a_n}{a_{n-1}}=\frac{i\epsilon\kappa}{2},\qquad
\lim_{n\to-\infty}n\,\frac{a_n}{a_{n+1}}=-\frac{i\epsilon\kappa}{2} .
\end{equation}
Such a solution decreases factorially in both directions, which is the condition for the MST series to converge. For generic $\nu$ it does not exist, because the solution that is minimal as $n\to+\infty$ is dominant as $n\to-\infty$. The explicit form of this condition, a characteristic equation for $\nu$, will be presented later in \cref{eq:nu-char}. Only $\beta_n$ and the products $\alpha_n\gamma_{n+1}$ enter the equation for $\nu$:
\ie\label{eq:nu-coef}
\beta_n&=(n+\nu)(n+\nu+1)-\lambda-s(s+1)+\epsilon^2+\epsilon(\epsilon-m\chi)
+\frac{\epsilon(\epsilon-m\chi)(s^2+\epsilon^2)}{(n+\nu)(n+\nu+1)},\\
\alpha_n\gamma_{n+1}&=\frac{\epsilon^2\left[(n+\nu+1+s)^2+\epsilon^2\right]\left[(n+\nu+1-s)^2+\epsilon^2\right]\left[\kappa^2(n+\nu+1)^2+(\epsilon-m\chi)^2\right]}{(n+\nu+1)^2(2n+2\nu+3)(2n+2\nu+1)} .
\fe
At rational $\chi$ both are rational functions of $\nu$ and $\epsilon$ with rational coefficients, so no square roots or factors of $\mathrm i$ appear. The unknown is
\ie\label{eq:nu-series}
\nu(\epsilon)=\ell+\sum_{k=2}^{K}\nu_k\,\epsilon^k+\mathcal O(\epsilon^{K+1}),
\fe
where the truncation order is
\begin{equation}
K=332\quad(\chi=0),\qquad K=333\quad(\chi\neq0);
\end{equation}
for $\chi=0$ only even powers of $\epsilon$ occur. Since $\epsilon=2mv^3$, this truncation retains all terms through $v^{1000}$, i.e.\ through 500PN. The same procedure can be carried to higher orders, including those used to study the analytic structure of $\nu$.

The angular separation constant is
\begin{equation}\label{eq:nu-lambda}
\lambda(\epsilon)=
\begin{cases}
(\ell-1)(\ell+2), & \chi=0,\\
A_{s\ell m}(c)+c^2-2mc, & \chi\ne0,
\end{cases}
\qquad c=a\omega=\frac{\chi\epsilon}{2},
\end{equation}
where $A_{s\ell m}$ is the eigenvalue of the spin-weighted spheroidal harmonic ${}_sS_{\ell m}(\theta)$ of the mode, defined by the angular Teukolsky equation~\cite{Teukolsky:1973ha}
\begin{equation}\label{eq:nu-angeq}
\Big[\frac{1}{\sin\theta}\frac{d}{d\theta}\Big(\sin\theta\frac{d}{d\theta}\Big)+c^2\cos^2\theta-2cs\cos\theta-\frac{(m+s\cos\theta)^2}{\sin^2\theta}+s+A_{s\ell m}\Big]{}_sS_{\ell m}=0 .
\end{equation}
To solve it, we expand the harmonic in spin-weighted spherical harmonics, which solve \cref{eq:nu-angeq} at $c=0$,
\begin{equation}\label{eq:nu-expand}
{}_sS_{\ell m}(\theta)\ \propto\ \sum_{j\ge\max(|s|,|m|)}b_j\,\Phi_j(\theta),\qquad \Phi_j\propto{}_sY_{jm} .
\end{equation}
The expansion coefficients $b_j$ and the eigenvalue $A_{s\ell m}$ are the unknowns. The basis functions $\Phi_j$ are normalized such that multiplication by $\cos\theta$ acts as the three-term relation
\begin{equation}\label{eq:nu-cos}
\cos\theta\,\Phi_j=\Phi_{j+1}+d_j\Phi_j+C_j^2\Phi_{j-1},
\end{equation}
with the rational coefficients
\begin{equation}
d_j=-\frac{ms}{j(j+1)},\qquad
C_j^2=\frac{(j^2-m^2)(j^2-s^2)}{j^2(4j^2-1)},\qquad j\ge\max(|s|,|m|).
\end{equation}
Inserting \cref{eq:nu-expand} into \cref{eq:nu-angeq} turns the angular equation into a matrix eigenvalue problem for the vector $b$ of expansion coefficients,
\begin{equation}\label{eq:nu-angmatrix}
\begin{gathered}
\big(\mathsf D+2sc\,\mathsf C-c^2\,\mathsf C^2\big)\,b=A_{s\ell m}\,b,\\[6pt]
b=\begin{pmatrix} b_{j_0}\\ b_{j_0+1}\\ b_{j_0+2}\\ \vdots\end{pmatrix},\qquad
\mathsf D=\begin{pmatrix} D_{j_0} & & & \\ & D_{j_0+1} & & \\ & & D_{j_0+2} & \\ & & & \ddots \end{pmatrix},\qquad
\mathsf C=\begin{pmatrix} d_{j_0} & C_{j_0+1}^2 & & \\ 1 & d_{j_0+1} & C_{j_0+2}^2 & \\ & 1 & d_{j_0+2} & \ddots \\ & & \ddots & \ddots \end{pmatrix},\\[6pt]
D_j=j(j+1)-s(s+1),\qquad j_0=\max(|s|,|m|) .
\end{gathered}
\end{equation}
The diagonal matrix $\mathsf D$ contains the eigenvalues at $c=0$, and the tridiagonal matrix $\mathsf C$ represents multiplication by $\cos\theta$ in the basis $\Phi_j$: its action on $b$ gives the expansion coefficients of $\cos\theta\,{}_sS_{\ell m}$.
We expand the eigenvalue and the coefficients $b_j$ in powers of $c$:
\begin{equation}
\begin{aligned}
A_{s\ell m}(c)&=\ell(\ell+1)-s(s+1)+\sum_{k\ge1}A_kc^k,\\
b_j(c)&=\delta_{j\ell}+\sum_{k\ge1}b_j^{(k)}c^k,\qquad b_\ell^{(k)}=0\quad(k\ge1).
\end{aligned}
\end{equation}
Equating coefficients gives
\ie\label{eq:nu-angrec}
A_k&=2s(\mathsf Cb^{(k-1)})_\ell-(\mathsf C^2b^{(k-2)})_\ell,\\
b_j^{(k)}&=\frac{-2s(\mathsf Cb^{(k-1)})_j+(\mathsf C^2b^{(k-2)})_j+\sum_{r=1}^{k-1}A_rb_j^{(k-r)}}{j(j+1)-\ell(\ell+1)},\qquad j\neq \ell,
\fe
which we solve order by order in $c$, starting from
\begin{equation}
b_j^{(0)}=\delta_{j\ell},\qquad b_j^{(-1)}\equiv0 .
\end{equation}
The second relation is a convention: it removes the terms containing $b^{(k-2)}$ at $k=1$. At order $c^k$, only the components with $|j-\ell|\le k$ are nonzero.
 
\subsection{Radial solutions and circular-orbit source}
{The circular-orbit source samples the ingoing radial solution $R^{\rm in}$ and its first two derivatives at the particle, all normalized by the incoming amplitude at infinity. We construct $R^{\rm in}$ from two solutions labelled by $q=\nu$ and $q=-\nu-1$, the exponents that replace $\ell$ in the near-zone power laws. Each solution contributes one term to \cref{eq:factorization}. Removing its closed-form factors leaves a series in $v$ with constant term one.}

{We take $\kappa>0$ and define
\begin{equation}
\tau\equiv\frac{\epsilon-m\chi}{\kappa} .
\end{equation}
The time dependence is $e^{-i\omega t}$ with $\omega>0$, and we consider the modes $\ell=m=2,\dots,5$ of a prograde orbit. The radial function $R(r)$ of each mode satisfies the Teukolsky equation~\cite{Teukolsky:1973ha}
\ie\label{eq:wf-teuk}
\Delta^2\frac{d}{dr}\Big(\frac1\Delta\frac{dR}{dr}\Big)+\Big[\frac{\mathcal K^2+4i(r-1)\mathcal K}{\Delta}-8i\omega r-\lambda\Big]R=0,
\qquad \Delta=(r-r_+)(r-r_-),\qquad \mathcal K=(r^2+\chi^2)\,\omega-m\chi ,
\fe
where $\lambda$ is given in \cref{eq:nu-lambda} and
\begin{equation}
r_\pm=1\pm\kappa
\end{equation}
are the radii of the outer and inner horizons. Near the outer horizon, the two independent solutions of \cref{eq:wf-teuk} behave as
\begin{equation}
(r-r_+)^{2-\frac i2(\epsilon+\tau)}\qquad\text{and}\qquad (r-r_+)^{\frac i2(\epsilon+\tau)} ,
\end{equation}
which describe waves that are ingoing and outgoing at the horizon, respectively. The solution $R^{\rm in}$ is defined by the purely ingoing boundary condition, i.e.\ by the absence of the second behaviour. At infinity it is a superposition of an incoming and an outgoing wave,
\ie\label{eq:wf-asym}
R^{\rm in}\;\to\;B^{\rm inc}\,\frac{e^{-i\omega r_*}}{r}+\dots\quad(r\to\infty),\qquad
r_*=r+\frac{2r_+}{r_+-r_-}\ln\frac{r-r_+}{2}-\frac{2r_-}{r_+-r_-}\ln\frac{r-r_-}{2},
\fe
where the dots denote the outgoing wave, proportional to $r^3e^{i\omega r_*}$, and $r_*$ is the tortoise coordinate. The latter satisfies
\begin{equation}
\frac{dr_*}{dr}=\frac{r^2+\chi^2}{\Delta},\qquad r_*\big|_{\chi=0}=r+2\ln\Big(\frac r2-1\Big),
\end{equation}
with the integration constant fixed as in \cref{eq:wf-asym}. The coefficient $B^{\rm inc}$ is the amplitude of the incoming wave at infinity. Since only the ratio $R^{\rm in}/B^{\rm inc}$ enters below, the normalization of $R^{\rm in}$ is immaterial. With this choice of the integration constant, $1/B^{\rm inc}$ contains the factor
\begin{equation}
(2\epsilon)^{i\epsilon}=(4M\omega)^{2iM\omega}
\end{equation}
that appears in \cref{eq:factorization}.}

We consider two solutions, labelled by $q=\nu$ and $q=-\nu-1$, of the form
\ie\label{eq:wf-sol}
R_q(r)&=e^{-y/2}\Big(\frac{r-r_+}{r-r_-}\Big)^{2-\frac i2(\epsilon+\tau)}\,y^{\,q+2}\,G_q(y),\qquad y\equiv2i\omega(r-r_-),\\
G_q(y)&\equiv\Big[\xi(y)+\eta(y)\,\big(q+3+i\epsilon+y\,\partial_y\big)\Big]\,{}_1F_1(q+3+i\epsilon;\,2q+2;\,y),\\
\xi(y)&=1+\sum_{j\ge1}\xi_j\,y^{-j},\qquad \eta(y)=\sum_{j\ge1}\eta_j\,y^{-j},
\fe
where ${}_1F_1$ is Kummer's confluent hypergeometric function and $(z)_n$ is the Pochhammer symbol,
\begin{equation}
{}_1F_1(a;b;y)=\sum_{n\ge0}\frac{(a)_n}{(b)_n\,n!}\,y^n,\qquad (z)_n\equiv\frac{\Gamma(z+n)}{\Gamma(z)} .
\end{equation}
The power $y^{\,q+2}$ is defined on the branch $\arg y=\pi/2$,
\begin{equation}
y^{\,q+2}=\exp\Big[(q+2)\Big(\ln|y|+\frac{i\pi}2\Big)\Big].
\end{equation}
All other non-integer powers in the radial solutions and in their normalization have positive real bases and are defined with the real logarithm.

In \cref{eq:wf-sol}, the variable $y$ is, up to a factor of $i$, the distance from the inner horizon in units of $1/(2\omega)$. It is small in the near zone, $\omega r\ll1$, and large in the wave zone, $\omega r\gg1$. The factor $e^{-y/2}y^{\,q+2}{}_1F_1$ describes a flat-space wave subject to the centrifugal barrier of angular momentum $q$ and to the $1/r$ tail of the potential, and is exact in $\omega r$. In the near zone it reduces to
\begin{equation}
e^{-y/2}y^{\,q+2}{}_1F_1\ \propto\ \begin{cases} r^{\nu+2}, & q=\nu,\\ r^{1-\nu}, & q=-\nu-1,\end{cases}\qquad \omega r\ll1 ,
\end{equation}
i.e.\ to the growing and decaying static solutions with $\ell$ replaced by $\nu$. The power of $(r-r_+)/(r-r_-)$ enforces the ingoing boundary condition at the horizon, and the series $\xi$ and $\eta$ in $1/y$ account for the short-range part of the potential. Up to a constant, $R_q$ is the Coulomb-wave series solution of Refs.~\cite{Mano:1996vt,Sasaki:2003xr} with exponent $q$; the form of \cref{eq:wf-sol} is that of Refs.~\cite{Cipriani:2025ikx,Cipriani:2026xmx}.

{We insert \cref{eq:wf-sol} in \cref{eq:wf-teuk} and use the differential equation of ${}_1F_1$. We require the coefficients of ${}_1F_1$ and of its derivative to vanish separately; this makes $\xi$ and $\eta$ the same for both $q$. For $j\ge1$ this gives
\ie\label{eq:wf-rec}
\begin{pmatrix} j & 0\\ 0 & j-1\end{pmatrix}u_j&=\mathsf P_j\,u_{j-1}+2i\kappa\epsilon\,\mathsf Q_j\,u_{j-2},\qquad
u_j\equiv\begin{pmatrix}\xi_j\\ \eta_j\end{pmatrix},\qquad u_0=\begin{pmatrix}1\\ 0\end{pmatrix},\qquad u_{-1}=\begin{pmatrix}0\\ 0\end{pmatrix},\\[4pt]
\mathsf P_j&=\begin{pmatrix}
-(j-1)\big(j+4+2i(1-\kappa)\epsilon\big)-\mu & 2(j-1)\,\vartheta\\[2pt]
-2(j-1) & (j-1)\big(j-6-2i(1-\kappa)\epsilon\big)+\mu+2i\kappa\epsilon\big(2-i(\epsilon+\tau)\big)
\end{pmatrix},\\[4pt]
\mathsf Q_j&=\begin{pmatrix}
(j+3)\big(j+1+i(\epsilon-\tau)\big)+\vartheta & -\big(2j-1-i(\epsilon+\tau)\big)\,\vartheta\\[2pt]
2j-1-i(\epsilon+\tau) & -(j-2-2i\epsilon)\big(j-4-i(\epsilon+\tau)\big)-\vartheta
\end{pmatrix},\\[4pt]
\vartheta&\equiv(\nu+3+i\epsilon)(\nu-2-i\epsilon),\qquad \mu\equiv\vartheta+4-\lambda+5i(1-\kappa)\epsilon .
\fe
The constants $\vartheta$ and $\mu$ are invariant under $\nu\to-\nu-1$. As a linear system for $u_1,u_2,\dots$, \cref{eq:wf-rec} is block lower-triangular, and we refer to the equation with index $j$ as row $j$. In row $j=1$ the matrix on the left-hand side is singular. Its first component gives
\begin{equation}
\xi_1=-\mu ,
\end{equation}
whereas its second component is satisfied identically. The recurrence therefore does not fix $\eta_1$: for any value of $\eta_1$, the rows $j\ge2$ determine all the remaining coefficients uniquely.}

We fix $\eta_1$, as a power series in $\epsilon$, by requiring that, at each order in $\epsilon$, the series $\xi(y)$ and $\eta(y)$ contain only finitely many powers of $1/y$. Equivalently, the leading power of $\epsilon$ in $\xi_j$ and $\eta_j$ must increase without bound with $j$. This is the form required in the PN regime: there the orbit lies in the near zone, where $y$ is of order $v$ while $\epsilon$ is of order $v^3$, so that negative powers of $y$ must be accompanied by sufficiently high powers of $\epsilon$. When $\nu$ is the renormalized angular momentum defined by \cref{eq:nu-rec}, this requirement selects a unique series for $\eta_1$. The procedure used to compute it will be presented later in Sec.~\ref{sec:S-radial-series}.

{The two radial solutions are now fixed. Each has an incoming amplitude $B^{\rm inc}_q$ at infinity. To obtain $R^{\rm in}$, we combine them so that the outgoing wave cancels at the horizon:
\ie\label{eq:wf-in}
R_q\;&\to\;B^{\rm inc}_q\,\frac{e^{-i\omega r_*}}{r}+\dots,\qquad
B^{\rm inc}_q=\frac{i\,e^{i\pi(q+\ell)/2}\,e^{i\omega r_-}}{\epsilon\,(2\epsilon)^{i\epsilon}\,T_q},\qquad
T_q=e^{\pi\epsilon/2-i\pi(q-\ell)/2}\,\frac{\Gamma(q-1-i\epsilon)}{\Gamma(2q+2)},\\
\frac{R^{\rm in}}{B^{\rm inc}}&=\frac{1}{1-\Lambda}\Big[\frac{R_\nu}{B^{\rm inc}_\nu}-\Lambda\,\frac{R_{-\nu-1}}{B^{\rm inc}_{-\nu-1}}\Big],
\fe
{where $T_q$ is given by \cref{eq:T} with $\nu$ replaced by $q$. The series $\xi$ and $\eta$ do not contribute to $B^{\rm inc}_q$, which is determined by the asymptotic form of the Kummer function alone. Up to elementary factors,
\begin{equation}
\frac{1}{B^{\rm inc}_q}\ \propto\ (2\epsilon)^{i\epsilon}\,T_q ,
\end{equation}
which is the origin of the closed-form factors in \cref{eq:factorization}. The factor $\Lambda$ is minus the ratio of the incoming amplitudes that the two solutions contribute to $R^{\rm in}$. It coincides with the $\Lambda$ of \cref{eq:factorization}; its explicit expression will be presented later in \cref{eq:wf-Lambda}.}}

{We now evaluate the normalized solution and its radial derivatives at the position of the particle. For the circular orbit,
\ie\label{eq:wf-orbit}
r_0=\frac{(1-\chi v^3)^{2/3}}{v^{2}},\qquad v^2(r_0-r_-)=(1-\chi v^3)^{2/3}-(1-\kappa)v^2,\qquad
\hat S^{(0)}=\frac{1-2/r_0+\chi/r_0^{3/2}}{\sqrt{1-3/r_0+2\chi/r_0^{3/2}}},
\fe
where $\hat S^{(0)}$ is the energy per unit mass of the particle, as in \cref{eq:factorization}. By the second relation of \cref{eq:wf-orbit}, the variable $y$ takes the value
\begin{equation}\label{eq:wf-y0}
y=2imv\cdot v^2(r_0-r_-)
\end{equation}
on the orbit. For a particle of unit mass, the amplitude of a mode with even $\ell+m$ at infinity is
\ie\label{eq:wf-Z}
Z_{\ell m}=\frac{4\pi i\,\mathcal S_0\,\hat S^{(0)}}{m\sqrt{r_0}\,\big(1-2/r_0+\chi/r_0^{3/2}\big)}\;
\frac{\sigma_0R^{\rm in}+\sigma_1\,\partial_rR^{\rm in}+\sigma_2\,\partial_r^2R^{\rm in}}{B^{\rm inc}}\bigg|_{r=r_0},
\qquad h_{\ell m}=\frac{2Z_{\ell m}}{\omega^2}.
\fe
The coefficients $\sigma_i$ in \cref{eq:wf-Z} are
\ie\label{eq:wf-source}
\sigma_2&=\frac{\varrho^2}{8}S,\qquad
\sigma_1=-\frac{i\varrho}{4}S_1-\frac{\varrho^2}{4}\Big(i\zeta+\frac1{r_0}\Big)S,\\
\sigma_0&=-\frac18\Big(S_2-\frac{2i\chi}{r_0}S_1\Big)+\frac{i\varrho}{4}\Big(i\zeta+\frac{2}{r_0}\Big)S_1
-\frac{\varrho^2}{8}\Big(\zeta^2+i\,\partial_r\zeta-\frac{2i\zeta}{r_0}\Big)S,
\fe
with $c=\chi\epsilon/2$ as in \cref{eq:nu-lambda} and
\begin{equation}
\varrho\equiv\sqrt{r_0}-\chi .
\end{equation}
The local radial wavenumber and its derivative, evaluated on the orbit, are
\begin{equation}
\zeta\equiv\frac{\mathcal K}{\Delta}\bigg|_{r_0}=\frac{\omega r_0^{3/2}\varrho}{\Delta_0},\qquad
\partial_r\zeta=\frac{2r_0\omega-2(r_0-1)\zeta}{\Delta_0},\qquad \Delta_0\equiv\Delta(r_0),
\end{equation}
and the angular combinations are
\begin{equation}
S_1\equiv S'+(c-m)S,\qquad
S_2\equiv S''+2(c-m)S'+[(c-m)^2-2]S.
\end{equation}
Here $S$, $S'$ and $S''$ denote the spheroidal harmonic and its first two $\theta$-derivatives on the equatorial plane, in units of the constant $\mathcal S_0$ that appears in \cref{eq:wf-Z}; they will be presented later in \cref{eq:wf-S}. The coefficients $\sigma_i$ weight the contributions of $R^{\rm in}$ and of its first two radial derivatives at the orbital radius. Apart from $r_0$, the orbit enters only through $\varrho$ and $\hat S^{(0)}$.}

The source term of a circular orbit involves the unit-normalized spheroidal harmonic and its first two $\theta$-derivatives only on the equatorial plane. We normalize all three by the equatorial value of the corresponding spherical harmonic,
\begin{equation}
\mathcal S_0={}_{-2}Y_{\ell\ell}(\pi/2,0),
\end{equation}
so that $S$, $S'$ and $S''$ have rational PN coefficients. In terms of the expansion coefficients $b_j$ of \cref{eq:nu-expand},
\ie\label{eq:wf-S}
\big(S,S',S''\big)&=\frac{\sum_jb_j\,(\phi_j,\phi_j',\phi_j'')}{\big(\sum_jn_j\,b_j^2\big)^{1/2}},\qquad n_\ell=1,\quad n_j=C_j^2\,n_{j-1},\qquad
\mathcal S_0=\frac{(-1)^\ell}{2^\ell}\sqrt{\frac{(2\ell+1)!}{4\pi\,(\ell-2)!\,(\ell+2)!}},\\
\phi_{j+1}&=-d_j\phi_j-C_j^2\phi_{j-1}, \qquad
\phi'_{j+1}=-\phi_j-d_j\phi'_j-C_j^2\phi'_{j-1}, \qquad
\phi''_{j+1}=-2\phi'_j-d_j\phi''_j-C_j^2\phi''_{j-1},
\fe
Here $n_j$ is the squared norm of $\Phi_j$ relative to that of $\Phi_\ell$, and $\phi_j$, $\phi'_j$ and $\phi''_j$ are the equatorial values of the basis functions and of their derivatives, divided by $\Phi_\ell(\pi/2)$. At order $c^k$ the sums extend from $j=\ell$ to $j=\ell+k$, with $b_\ell=1$. The recurrences in the second line follow from \cref{eq:nu-cos} and its first two $\theta$-derivatives at $\theta=\pi/2$, with the initial values
\begin{equation}
(\phi_\ell,\phi'_\ell,\phi''_\ell)=(1,-2,4-\ell);
\end{equation}
no lower component is required, since $C_\ell=0$. For $\chi=0$ these initial values are $(S,S',S'')$ themselves. The resulting coefficients $\sigma_2$, $\sigma_1$ and $\sigma_0$ are of leading order $v^{-2}$, $v^{-1}$ and $v^0$, respectively. Their PN coefficients are rational or $i$ times rational, and do not involve $\kappa$. With the harmonic of \cref{eq:wf-S}, the amplitude $Z_{\ell m}$ of \cref{eq:wf-Z} is minus that of Ref.~\cite{Sasaki:2003xr}.

\subsection{Factorized waveform amplitudes}
{\Cref{eq:wf-Z} is linear in $R^{\rm in}/B^{\rm inc}$, so that \cref{eq:wf-in} implies
\ie\label{eq:wf-split}
Z_{\ell m}=\frac{Z_\nu}{1-\Lambda}+\frac{Z_{-\nu-1}}{1-\Lambda^{-1}},
\fe
where $Z_q$ denotes the amplitude obtained from $R_q$ alone, normalized to unit incoming amplitude,
\begin{equation}
Z_q\equiv Z_{\ell m}\Big|_{R^{\rm in}/B^{\rm inc}\ \to\ R_q/B^{\rm inc}_q} .
\end{equation}
Comparison with \cref{eq:factorization,eq:H-def} shows that the two terms correspond to $H_\nu$ and $H_{-\nu-1}$. For the $m=\ell$ modes considered here, the Newtonian multipole in \cref{eq:factorization} is
\ie\label{eq:wf-hN}
h^{(N)}_{\ell\ell}=4\,(i\ell)^\ell\sqrt{\frac{\pi(\ell+1)(\ell+2)}{\ell(\ell-1)(2\ell+1)!}}\;v^{\ell},\qquad Z^{(N)}_{\ell\ell}\equiv\frac{\omega^2}{2}\,h^{(N)}_{\ell\ell},
\fe
for a particle of unit mass, with the factor $e^{-i\omega(t-r_*)}$ and the inverse distance factored out; $Z^{(N)}_{\ell\ell}$ is the corresponding amplitude. The building blocks are then given by
\ie\label{eq:wf-blocks}
\frac{Z_q}{Z^{(N)}_{\ell\ell}\,\hat S^{(0)}\,\frac{\Gamma(2\ell+2)}{\Gamma(\ell-1)}\,(2\epsilon)^{i\epsilon}\,(\epsilon r_0)^{q-\ell}\,T_q}
={}&-\frac{8}{(\ell+1)(\ell+2)}\,
\frac{\big[v^2(r_0-r_-)\big]^{\ell+2}\,e^{-i\omega r_0}}{(1-\chi v^3)^{1/3}\,\big(1-2/r_0+\chi/r_0^{3/2}\big)}
\Big(\frac{r_0-r_+}{r_0-r_-}\Big)^{2-\frac i2(\epsilon+\tau)}\\
&\times\Big(1-\frac{r_-}{r_0}\Big)^{q-\ell}\Big[\sigma_0+\sigma_1(\partial_r+\mathcal L_q)+\sigma_2(\partial_r+\mathcal L_q)^2\Big]G_q\Big|_{r=r_0},\\
\mathcal L_q\equiv{}&-i\omega+\Big(2-\frac i2(\epsilon+\tau)\Big)\Big(\frac1{r-r_+}-\frac1{r-r_-}\Big)+\frac{q+2}{r-r_-},
\fe
The left-hand side defines the two complex amplitudes of \cref{eq:factorization,eq:H-def,eq:wf-split},
\begin{equation}
f_{\ell\ell}e^{i\delta_{\ell\ell}}\quad(q=\nu),\qquad \tilde f_{\ell\ell}e^{i\tilde\delta_{\ell\ell}}\quad(q=-\nu-1),
\end{equation}
where we have used
\begin{equation}
2\omega r_0=\epsilon r_0,\qquad (4M\omega)^{2iM\omega}=(2\epsilon)^{i\epsilon} .
\end{equation}

The right-hand side follows by inserting \cref{eq:wf-sol,eq:wf-in} into the definition of $Z_q$ and using
\begin{equation}
\sqrt{r_0}=\frac{(1-\chi v^3)^{1/3}}{v} .
\end{equation}
The $\Gamma$ functions and the factor $e^{\pi\epsilon/2}$ in $1/B^{\rm inc}_q$ are absorbed into $T_q$, while the factors $(2\epsilon)^{i\epsilon}$ and $\hat S^{(0)}$ cancel. The phases of $e^{-i\pi(q+\ell)/2}$ and of $y^{q+2}$ cancel up to a power of $i$, which combines with $(i\ell)^\ell$ in \cref{eq:wf-hN}, and $\mathcal S_0$ cancels against the Newtonian normalization. As a result, the series on the right-hand side contains neither $\pi$ nor $\Gamma$ functions.}

\section{Modular computation of the waveform building blocks}
We solve the recurrences of the preceding section in truncated series modulo word-sized primes, then reconstruct the rational PN coefficients. \Cref{fig:wf-flow} shows how the angular eigenvalue and $\nu$ enter the calculation of the amplitudes, phases and the MST sums in $\Lambda$.

\begin{figure}[h]

\centering
\begin{tikzpicture}[font=\footnotesize, >={Stealth[length=4.5pt,width=3.5pt]},
  stepbox/.style={draw, line width=0.4pt, rounded corners=1.5pt, align=center, text width=2.9cm, inner sep=3pt, minimum height=0.9cm},
  flow/.style={->, line width=0.4pt}]
\node[stepbox, text width=2.0cm] (in) at (0,-1.3) {exact series\\ $\nu(\epsilon)$, $\lambda(\epsilon)$};
\node[stepbox] (S) at (3.56,0) {harmonic $S$, $S'$, $S''$\\ \cref{eq:wf-S}};
\node[stepbox] (sig) at (7.22,0) {source $\sigma_0$, $\sigma_1$, $\sigma_2$\\ \cref{eq:wf-source}};
\node[stepbox] (rec) at (3.56,-1.3) {rows $\xi_j$, $\eta_j$, \cref{eq:wf-rec}\\ $\eta_1$ from the far row $J$};
\node[stepbox] (G) at (7.22,-1.3) {$G_q$ and derivatives\\ at $r_0$, \cref{eq:wf-G}};
\node[stepbox] (blk) at (10.88,-0.65) {the two series\\ of \cref{eq:wf-blocks}};
\node[stepbox] (log) at (14.54,-0.65) {$f_{\ell\ell}$, $\delta_{\ell\ell}$, $\tilde f_{\ell\ell}$, $\tilde\delta_{\ell\ell}$\\ from the logarithms};
\node[stepbox] (an) at (3.56,-2.6) {MST coefficients $a_n$\\ \cref{eq:wf-mst}};
\node[stepbox] (UV) at (7.22,-2.6) {sums $U_\nu$, $V_\nu$\\ \cref{eq:wf-UV}};
\node[stepbox] (rat) at (14.54,-2.6) {ratio of sums in $\Lambda$\\ \cref{eq:wf-Lambda}};
\draw[dashed, line width=0.4pt, rounded corners=3pt] (1.3,0.85) rectangle (16.3,-3.3);
\node[fill=white, inner sep=2.5pt, anchor=west] at (1.75,0.85) {at each prime $p$: truncated power series, coefficients modulo $p$};
\draw[flow] (in.east) -- (rec.west);
\draw[flow] (in.east) -- ++(0.445,0) |- (S.west);
\draw[flow] (in.east) -- ++(0.445,0) |- (an.west);
\draw[flow] (S.east) -- (sig.west);
\draw[flow] (rec.east) -- (G.west);
\draw[flow] (sig.east) -- ++(0.27,0) |- ([yshift=4pt]blk.west);
\draw[flow] (G.east) -- ++(0.27,0) |- ([yshift=-4pt]blk.west);
\draw[flow] (blk.east) -- (log.west);
\draw[flow] (an.east) -- (UV.west);
\draw[flow] (UV.east) -- (rat.west);
\node[stepbox, text width=5.0cm] (crt) at (4.75,-4.4) {Chinese remainder theorem,\\ rational reconstruction, \cref{eq:nu-rr}};
\node[stepbox, text width=3.7cm] (ver) at (10.2,-4.4) {comparison at eight unused\\ primes, with larger cutoffs};
\node[stepbox] (out) at (14.54,-4.4) {exact coefficients\\ through $v^{1000}$};
\draw[flow] (4.75,-3.3) -- (crt.north) node[midway, right] {residues};
\draw[flow] (crt.west) -- (1.75,-4.4) -- (1.75,-3.3) node[pos=0.55, left] {more primes};
\draw[flow] (crt.east) -- (ver.west);
\draw[flow] (ver.east) -- (out.west);
\end{tikzpicture}
\caption{Order of the computation of the building blocks. The steps inside the dashed frame are done at each prime $p$. Primes are added until every coefficient is accepted by \cref{eq:nu-rr}, with the same bound on $|a|$ and $b$, and agrees at the primes not used.}
\label{fig:wf-flow}
\end{figure}
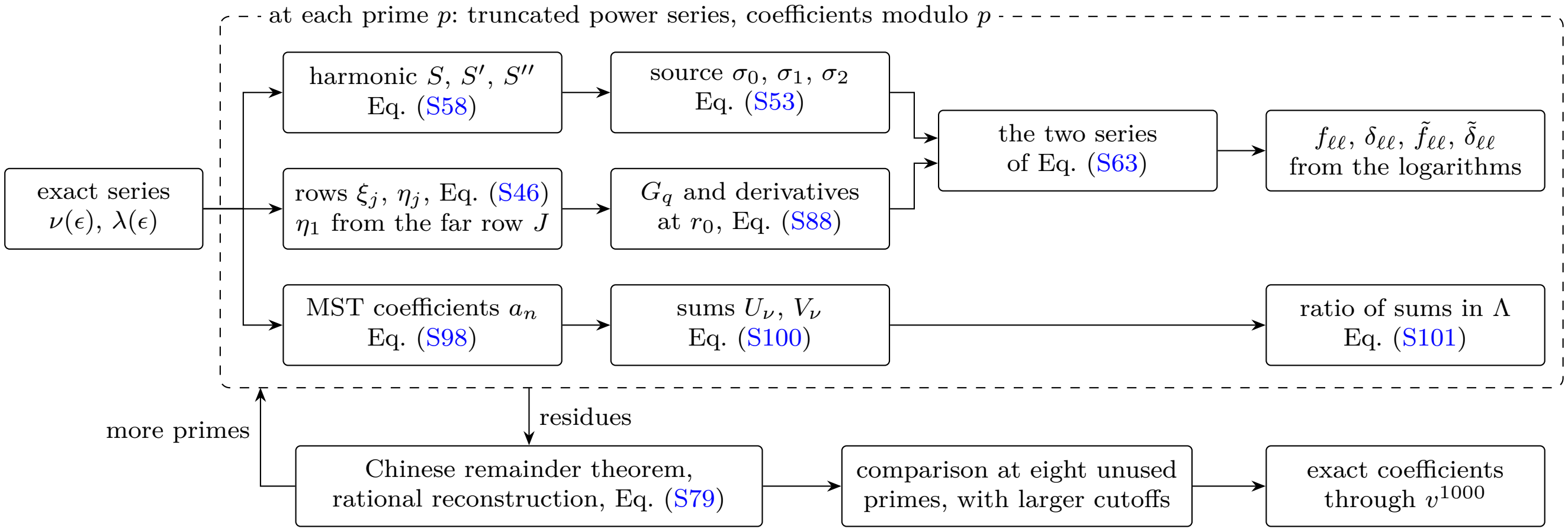

\subsection{Renormalized angular momentum modulo a prime}
We truncate the recurrence to the rows $|n|\le N$ by imposing
\ie\label{eq:nu-trunc}
a_{N+1}=a_{-N-1}=0,
\fe
and compute every series in $\epsilon$ to a working order $W$ that exceeds the target order $K$. Three rows require special treatment, because at $\nu=\ell$ and $\epsilon=0$
\begin{equation}
n+\nu=0\quad(n=-\ell),\qquad n+\nu+1=0\quad(n=-\ell-1),\qquad \beta_n=0\quad(n=-2\ell-1).
\end{equation}
Division by these quantities generates negative powers of $\epsilon$ at intermediate stages and reduces the number of known orders. We therefore choose
\begin{equation}
N>2\ell+1,\qquad W>K,
\end{equation}
and verify that the results are stable under an increase of both cutoffs. For $\ell=2$ and $\chi=0$, $N=167$ is sufficient for $K=332$.

Choose a word-sized prime $p$ and replace every rational number by
\ie\label{eq:nu-modp}
\frac ab\ \longmapsto\ a\,b^{-1}\bmod p,\qquad b\,b^{-1}\equiv1\pmod p .
\fe
The series solution is then computed in $\mathbb F_p$. A prime is rejected if any division needs the inverse of a multiple of $p$, including the leading coefficient of a series being inverted.

The iteration cannot start from $\nu=\ell$, since the rows $n=-\ell,-\ell-1$ would divide by zero. The $\epsilon^2$ term of the characteristic equation involves only the rows $n=0,\pm1$ and is linear in $\nu_2$:
\ie\label{eq:nu-seed}
\nu_2=\frac{1}{2\ell+1}\left[-[\epsilon^2]\beta_0+\frac{[\epsilon^2](\alpha_0\gamma_1)}{2\ell+2}-\frac{[\epsilon^2](\alpha_{-1}\gamma_0)}{2\ell}\right]_{\nu=\ell},
\fe
where $[\epsilon^k]$ denotes the coefficient of $\epsilon^k$, and the linear term vanishes, $\nu_1=0$. The iteration is initialized with
\begin{equation}
\nu^{[0]}=\ell+\nu_2\,\epsilon^2 ;
\end{equation}
for $\ell=2$ and $\chi=0$, $\nu_2=-107/210$.

Substitute the trial polynomial $\nu^{[j]}(\epsilon)$ into \cref{eq:nu-coef} before any division, and run, as series in $\epsilon$ modulo $p$,
\ie\label{eq:nu-inward}
D_N&=\beta_N, & D_n&=\beta_n-\frac{\alpha_n\gamma_{n+1}}{D_{n+1}}, && n=N-1,\dots,1,\\
E_{-N}&=\beta_{-N}, & E_n&=\beta_n-\frac{\alpha_{n-1}\gamma_n}{E_{n-1}}, && n=-N+1,\dots,-1.
\fe
This gives the characteristic function
\ie\label{eq:nu-char}
\mathcal C_N(\nu,\epsilon)=\beta_0-\frac{\alpha_0\gamma_1}{D_1}-\frac{\alpha_{-1}\gamma_0}{E_{-1}} .
\fe
Its $\nu$-derivative at fixed $\epsilon$ follows from the same recursion,
\ie\label{eq:nu-dinward}
\partial_\nu D_n=\partial_\nu\beta_n-\frac{\partial_\nu(\alpha_n\gamma_{n+1})}{D_{n+1}}+\frac{\alpha_n\gamma_{n+1}\,\partial_\nu D_{n+1}}{D_{n+1}^2},\qquad \partial_\nu D_N=\partial_\nu\beta_N,
\fe
and similarly for $E_n$ and $\mathcal C_N$. A series is inverted after its leading power of $\epsilon$ has been factored out, which reduces the number of known orders: if $g$ has leading power $\epsilon^r$ and is known through order $\epsilon^J$, then
\begin{equation}
g=\epsilon^r\big(g_0+g_1\epsilon+\dots\big)+\mathcal O(\epsilon^{J+1}),\qquad \frac1g=\epsilon^{-r}\Big(\frac1{g_0}+\dots\Big)+\mathcal O(\epsilon^{J+1-2r}),
\end{equation}
so that $1/g$ is known only through order $\epsilon^{J-2r}$. This reduction at the special rows is the reason for the condition $W>K$.

Update the whole series at once,
\ie\label{eq:nu-newton}
\nu^{[j+1]}=\nu^{[j]}-\frac{\mathcal C_N(\nu^{[j]},\epsilon)}{\partial_\nu\mathcal C_N(\nu^{[j]},\epsilon)} .
\fe
Since
\begin{equation}
\partial_\nu\mathcal C_N=2\ell+1+\mathcal O(\epsilon),
\end{equation}
each iteration approximately doubles the number of correct coefficients. We double the working precision at each stage, up to $\mathcal O(\epsilon^{K+1})$, iterating until the correction vanishes to the current precision.
\subsection{Rational reconstruction of $\nu$}
The runs at different primes are independent. For each coefficient we combine the residues with the Chinese remainder theorem, obtaining a residue $r$ modulo the product $\mathcal P$ of the primes. Rational reconstruction then finds coprime integers $a$ and $b>0$ with
\ie\label{eq:nu-rr}
a\equiv b\,r\pmod{\mathcal P},\qquad |a|\le A,\qquad b\le B,\qquad 2AB<\mathcal P .
\fe
The fraction is unique within these bounds if it exists, and is found with the extended Euclidean algorithm. We add primes until every reconstructed coefficient stabilizes, then compare with a direct run at a prime not used in the reconstruction. Independently, we increase $N$ and $W$ and require every coefficient through the target order to remain unchanged. Exact substitution of the reconstructed series into \cref{eq:nu-char} over $\mathbb Q$ provides a deterministic certificate. For the Schwarzschild $(2,2)$ mode, substituting $\epsilon=2mv^3$ gives
\ie
\nu=2-\frac{856}{105}v^6-\frac{54247456}{1157625}v^{12}+\mathcal O(v^{18}).
\fe

\subsection{Properties of $\nu$}\label{sec:S-nu-properties}
\subsubsection{Schwarzschild: continuation of the renormalized angular momentum}
We obtain $\nu$ by evaluating $c$ from its series and inverting $\cos2\pi\nu=c$. Recall that the inverse cosine of a complex number is
\begin{equation}\label{eq:arccos-def}
\arccos c=-i\log\!\left(c+i\sqrt{1-c^2}\right),
\end{equation}
which is multivalued through the logarithm and the square root. We take the principal branch of both, which gives the standard principal value, with $0\le{\rm Re}\arccos c\le\pi$. It is continuous in $c$ except across the two rays $c\ge1$ and $c\le-1$ of the real axis: the values on the two sides of the first ray are opposite, and those on the two sides of the second add up to $2\pi$. All solutions of $\cos2\pi\nu=c$ are then given by \cref{eq:nu-arccos}, where the integer $n$ and the sign are the freedom $\nu\to\nu+n$ and $\nu\to-\nu-1$ described above. On the real segment $0<M\omega<M\omega_1$, the renormalized angular momentum is given by $n=\ell$ and the minus sign. Following it continuously from there, the sign flips each time $c$ crosses the ray $c\ge1$, and the sign flips and $n$ shifts by one each time $c$ crosses the ray $c\le-1$. For example, going once around $M\omega_1$, $c$ crosses the second ray once, and back on the real segment $\nu$ becomes $\ell-1+\frac{1}{2\pi}\arccos c=2\ell-1-\nu$. Similarly, rotating $\epsilon$ at small $|\epsilon|$ from the real to the imaginary axis, $c$ crosses the first ray, and on the imaginary axis $\nu=\ell+\frac{1}{2\pi}\arccos c>\ell$.

\begin{figure}[h]
\centering
\includegraphics[width=\textwidth]{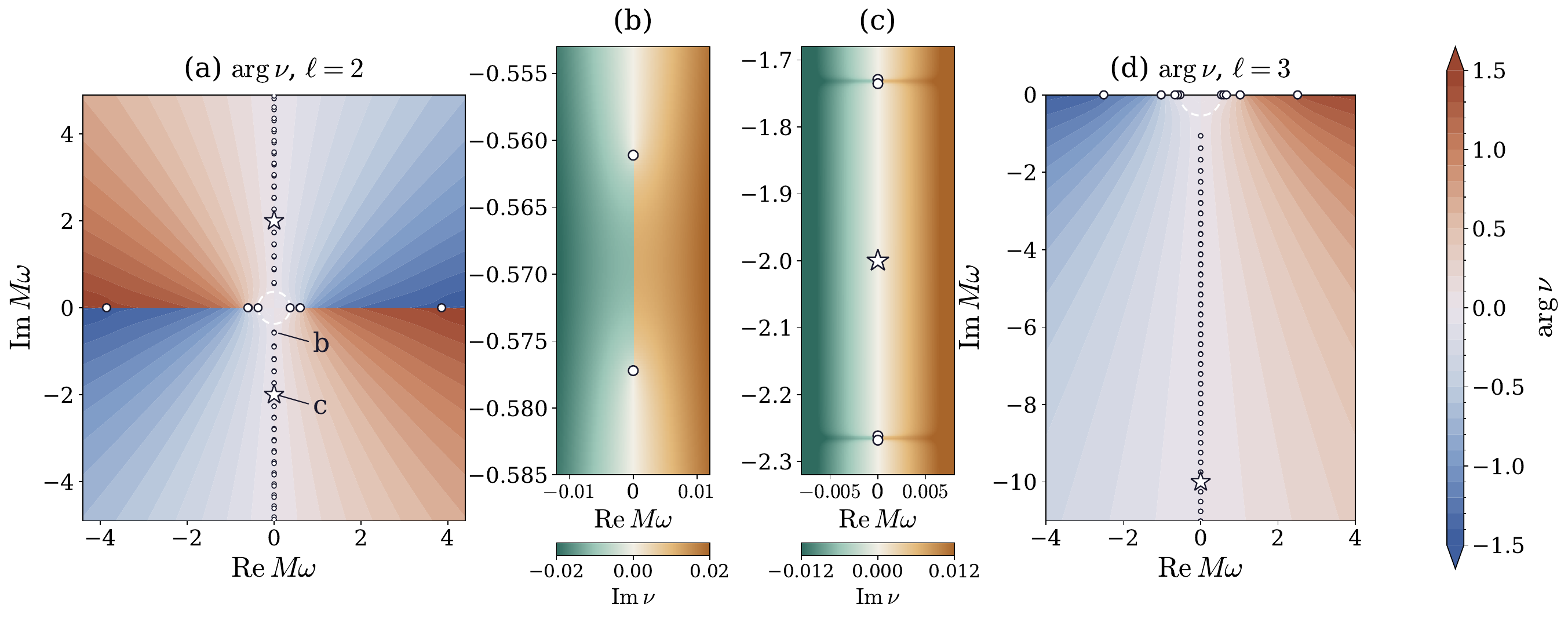}
\caption{Renormalized angular momentum $\nu$ in the complex $M\omega$ plane. (a), (d): phase of $\nu$ for $\ell=2$ and $\ell=3$, obtained from \cref{eq:nu-arccos} and continued from $M\omega=0$ along straight rays; the branch cuts are the segments of the axes on which $|\cos2\pi\nu|>1$. Circles: branch points, where $\cos2\pi\nu=\pm1$. Stars: the algebraically special frequencies, $M\omega=\pm2i$ for $\ell=2$ and $M\omega=-10i$ for $\ell=3$. Dashed circle: the radius of convergence $M\omega_1$ of the expansion of $\nu$. (b) ${\rm Im}\,\nu$ near the first pair of branch points on the negative imaginary axis for $\ell=2$: ${\rm Im}\,\nu$ changes sign across the short cut between them. (c) ${\rm Im}\,\nu$ near $M\omega=-2i$: the neighbouring pairs carry short cuts, while at the algebraically special frequency, where $\cos2\pi\nu$ touches $1$, there is none. Since $\nu(-M\omega)=\nu(M\omega)$ and $\nu(M\omega^*)=\nu(M\omega)^*$, the lower half-plane suffices for $\ell=3$.}
\label{fig:nu-plane}
\end{figure}

\Cref{fig:nu-plane} illustrates the continuation and the branch points. Only the nearest branch points enter the convergence arguments in the Letter. The first is at $M\omega=0.3699$ for $\ell=2$ and $0.5356$ for $\ell=3$. The further branch points relevant to the resummed series are at $M\omega=0.5611i$ for $\ell=2$ and $0.6651$ for $\ell=3$.

\subsubsection{Kerr: branch points and large-order behavior}
We continue $\nu$ as in the Schwarzschild case, using the Kerr data at $\chi=0.1,0.2,\dots,0.9$, which give $\nu$ through $\epsilon^{560}$. Two things change. First, $\nu$ now contains odd powers of $\epsilon$, starting with $\chi\epsilon^3/6$ for $\ell=m=2$, so $\nu(-M\omega)\neq\nu(M\omega)$. Only $\nu(M\omega^*)=\nu(M\omega)^*$ remains, so the upper half-plane is the mirror image of the lower one. Second, $\cos2\pi\nu$ is no longer entire. Its series in $\epsilon$ has the same radius of convergence as the series of the spheroidal eigenvalue, $\chi|M\omega|=2.997$ for $\ell=2$ and $3.891$ for $\ell=3$, and we obtain $\nu$ from \cref{eq:nu-arccos} inside this disk.

The branch point closest to the origin lies on the negative real axis, at $M\omega=-0.363$ for $\chi=0.1$ and $-0.325$ for $\chi=0.9$ when $\ell=2$, while the first one on the positive real axis stays between $0.378$ and $0.406$.

The amplitudes in \cref{eq:nu-asym-kerr} follow from $c=\cos2\pi\nu$, which is analytic at $\epsilon_\pm=2M\omega_\pm$. There $c=-1$, so $c+1\simeq2\pi^2(\nu-\ell+\frac12)^2$, and
\begin{equation}\label{eq:S-Cpm}
\nu\simeq\ell-\frac12-2\sqrt\pi\,C_\pm\Big(1-\frac{\epsilon}{\epsilon_\pm}\Big)^{1/2},\qquad C_\pm=-\frac{1}{2\pi^{3/2}}\sqrt{-\frac{\epsilon_\pm\,c'(\epsilon_\pm)}{2}} .
\end{equation}
With $\epsilon_\pm$ and $c'(\epsilon_\pm)$ from the series of $c$, the right-hand side of \cref{eq:nu-asym-kerr} reproduces the exact $\nu_{560}$ to $0.15\%$ for $\ell=2$ and $0.6\%$ for $\ell=3$, consistent with the $\mathcal O(1/k)$ correction; \cref{tab:S-kerr} lists the values.

\begin{table*}[h]
\caption{Branch points $M\omega_\pm$ and amplitudes $C_\pm$ of \cref{eq:nu-asym-kerr} for $\ell=m=2$ and $3$.}
\label{tab:S-kerr}
\begin{ruledtabular}
\begin{tabular}{ccccc|cccc}
 & \multicolumn{4}{c|}{$\ell=2$} & \multicolumn{4}{c}{$\ell=3$} \\
$\chi$ & $M\omega_-$ & $C_-$ & $M\omega_+$ & $C_+$ & $M\omega_-$ & $C_-$ & $M\omega_+$ & $C_+$ \\ \hline
$0.1$ & $-0.3627949080$ & $-0.18854539$ & $0.3776471477$ & $-0.17911610$ & $-0.5246029654$ & $-0.12762664$ & $0.5473637153$ & $-0.10654869$ \\
$0.2$ & $-0.3563698900$ & $-0.19219043$ & $0.3859835474$ & $-0.17346768$ & $-0.5142464660$ & $-0.13662958$ & $0.5596712268$ & $-0.09467955$ \\
$0.3$ & $-0.3505391731$ & $-0.19524232$ & $0.3944136207$ & $-0.16811127$ & $-0.5045324838$ & $-0.14471134$ & $0.5720663641$ & $-0.08342002$ \\
$0.4$ & $-0.3452305962$ & $-0.19780550$ & $0.4017355622$ & $-0.16526022$ & $-0.4954142218$ & $-0.15197161$ & $0.5829056250$ & $-0.07788921$ \\
$0.5$ & $-0.3403772875$ & $-0.19996936$ & $0.4060547963$ & $-0.16800442$ & $-0.4868438832$ & $-0.15850459$ & $0.5897312995$ & $-0.08442827$ \\
$0.6$ & $-0.3359209291$ & $-0.20180643$ & $0.4061726872$ & $-0.17688634$ & $-0.4787757060$ & $-0.16439538$ & $0.5923761014$ & $-0.09937731$ \\
$0.7$ & $-0.3318118463$ & $-0.20337453$ & $0.4027169894$ & $-0.18878088$ & $-0.4711671695$ & $-0.16971933$ & $0.5919371733$ & $-0.11704964$ \\
$0.8$ & $-0.3280080680$ & $-0.20471955$ & $0.3971024860$ & $-0.20059307$ & $-0.4639793931$ & $-0.17454253$ & $0.5890686658$ & $-0.13528934$ \\
$0.9$ & $-0.3244741651$ & $-0.20587799$ & $0.3904344467$ & $-0.21096974$ & $-0.4571771442$ & $-0.17892264$ & $0.5842479225$ & $-0.15319048$ \\
\end{tabular}
\end{ruledtabular}
\end{table*}

\subsection{Radial series, amplitudes and phases}\label{sec:S-radial-series}
We reconstruct the rational coefficients of the $v$ series for $f_{\ell\ell}$, $\delta_{\ell\ell}$, $\tilde f_{\ell\ell}$ and $\tilde\delta_{\ell\ell}$. As for $\nu$ in Secs.~IV.A and IV.B, we compute each coefficient modulo several primes, combine the residues with the Chinese remainder theorem, and recover the rational number by \cref{eq:nu-rr}.

We now describe how $\eta_1$ is computed. The recurrence \cref{eq:wf-rec} is linear, and its first row leaves $\eta_1$ free. Every coefficient in the rows $j\ge2$ therefore depends linearly on $\eta_1$. In particular, for any row index $J$,
\begin{equation}\label{eq:wf-etaJ}
\eta_J=a_J+b_J\,\eta_1 ,
\end{equation}
where $a_J$ and $b_J$ are power series in $\epsilon$ that follow from the recurrence alone: $a_J$ is the value of $\eta_J$ for $\eta_1=0$, and $b_J$ is the coefficient of $\eta_1$, whose expansion starts at order $\epsilon$. For the series $\eta_1$ selected by the requirement stated after \cref{eq:wf-rec}, the leading power of $\epsilon$ in $\eta_J$ grows with $J$,
\begin{equation}
\eta_J=\begin{cases}\mathcal O(\epsilon^{J-1}), & \text{Kerr},\\ \mathcal O(\epsilon^{J}), & \text{Schwarzschild}.\end{cases}
\end{equation}
Solving \cref{eq:wf-etaJ} for $\eta_1$ gives
\begin{equation}
\eta_1=-\frac{a_J}{b_J}+\frac{\eta_J}{b_J},\qquad \frac{\eta_J}{b_J}=\begin{cases}\mathcal O(\epsilon^{J-2}), & \text{Kerr},\\ \mathcal O(\epsilon^{J-1}), & \text{Schwarzschild},\end{cases}
\end{equation}
where one order is lost in the division because $b_J$ starts at order $\epsilon$. The first term is known from the recurrence, and the second term lies beyond any given order if $J$ is large enough. To obtain $\eta_1$ through order $\epsilon^k$, we therefore set $\eta_J=0$ at a row with
\begin{equation}
J\ge\begin{cases}k+3, & \text{Kerr},\\ k+2, & \text{Schwarzschild},\end{cases}
\end{equation}
that is, we take $\eta_1=-a_J/b_J$ and truncate it at order $\epsilon^k$. As a check, we verify that row $J+1$ yields the same coefficients through $\epsilon^k$. For $\ell=2$ and $\chi=0$, we obtain
\begin{equation}
\eta_1=-i\epsilon-\frac{37}{42}\epsilon^2+\frac{11}{14}i\epsilon^3+\dots .
\end{equation}

{We evaluate $G_q$ in \cref{eq:wf-blocks} from the series
\begin{equation}\label{eq:wf-G}
G_q=\sum_{j\ge0}\sum_{n\ge0}\frac{(q+3+i\epsilon)_n}{(2q+2)_n\,n!}\,\big[\xi_j+(q+3+i\epsilon+n)\,\eta_j\big]\,y^{\,n-j}.
\end{equation}
We take the radial derivatives at fixed $\omega$ before substituting the circular-orbit relation.}

We then expand the right-hand side of \cref{eq:wf-blocks} in powers of $v$. On the orbit, all its ingredients are functions of $v$ alone: by \cref{eq:wf-orbit,eq:wf-y0},
\begin{equation}
y^{n-j}=(2imv)^{n-j}\big[v^2(r_0-r_-)\big]^{n-j},\qquad \omega r_0=\ell v(1-\chi v^3)^{2/3},\qquad \frac{r_0-r_+}{r_0-r_-}=1-\frac{2\kappa v^2}{v^2(r_0-r_-)} ,
\end{equation}
where $v^2(r_0-r_-)$ is a power series in $v$ with constant term $1$, given in \cref{eq:wf-orbit}. Apart from the numerical prefactor and the bracket acting on $G_q$, every factor on the right-hand side of \cref{eq:wf-blocks} is therefore a power series in $v$ with constant term $1$. Factors raised to non-integer powers are defined through their logarithm, on the branch that vanishes at $v=0$. The bracket acting on $G_q$ starts with a constant,
\begin{equation}
\Big[\sigma_0+\sigma_1(\partial_r+\mathcal L_q)+\sigma_2(\partial_r+\mathcal L_q)^2\Big]G_q\Big|_{r=r_0}=-\frac{(\ell+1)(\ell+2)}{8}+\dots,
\end{equation}
which is the inverse of the prefactor $-8/[(\ell+1)(\ell+2)]$. Both building blocks are thus power series in $v$ with constant term $1$. For $\ell=2$, for example, the prefactor is $-2/3$, the bracket starts with $-3/2$, and the Newtonian multipole of \cref{eq:wf-hN} is
\begin{equation}
h^{(N)}_{22}=-8\sqrt{\frac\pi5}\,v^2 .
\end{equation}

{In \cref{eq:wf-G}, negative powers of $\epsilon$ arise only for $q=-\nu-1$, through the coefficients of the Kummer series,
\begin{equation}
\frac{(q+3+i\epsilon)_n}{(2q+2)_n\,n!}\bigg|_{q=-\nu-1}=\frac{(2-\nu+i\epsilon)_n}{(-2\nu)_n\,n!} .
\end{equation}
Since $\nu=\ell+\mathcal O(\epsilon^2)$, the numerator contains the factor $\ell-\nu+i\epsilon$, of order $\epsilon$, for $n\ge\ell-1$, and the denominator contains the factor $2\ell-2\nu$, of order $\epsilon^2$, for $n\ge2\ell+1$. The coefficients are therefore of order $\epsilon^{-1}$ for $n\ge2\ell+1$. As in \cref{eq:nu-dinward}, we factor out the leading power of the denominator before dividing, and retain the resulting Laurent series, which starts at $\epsilon^{-1}$. The division reduces the number of known orders in $\epsilon$ by two.

On the orbit, $y^n/\epsilon$ starts at $v^{n-3}$, so a calculation through $v^{1000}$ needs terms through $n=1003$. For Schwarzschild we kept the coefficients through $\epsilon^{349}$. For Kerr we worked directly in $v$, keeping terms through $v^{1006}$ and $n=1009$ before truncating at $v^{1000}$.}

{We take the formal logarithm modulo $p$, with zero constant term; the prime exceeds all denominators introduced by the logarithm and exponential series. Separating its real and imaginary parts coefficient by coefficient gives
\begin{equation}
\begin{aligned}
\log f_{\ell m}&={\rm Re}\log(f_{\ell m}e^{i\delta_{\ell m}}),\\
\delta_{\ell m}&={\rm Im}\log(f_{\ell m}e^{i\delta_{\ell m}}).
\end{aligned}
\end{equation}
Exponentiating gives $f_{\ell m}$. The same procedure gives $\tilde f_{\ell m}$ and $\tilde\delta_{\ell m}$. For real $v$ these are the modulus and phase of each term, continuous from $f_{\ell m}=1$, $\delta_{\ell m}=0$ at $v=0$.}

\subsection{Local behavior of the building blocks}
The series obtained in the preceding subsection have a finite radius of convergence. For the Schwarzschild $(2,2)$ mode it equals $x_c$, given in \cref{eq:xc}, for every series except that of $\delta_{22}$. At $x=x_c$ the frequency of the mode, $M\omega=2x^{3/2}$, equals $M\omega_1$, the nearest branch point of $\nu$ discussed in Sec.~\ref{sec:S-nu-properties}. This subsection gives the expansions of the building blocks around $x_c$ that are referred to in the Letter.

Here $\chi=0$ and $u=1-(x/x_c)^{3/2}$. Like $\nu$, $f_{22}$ and $\tilde\delta_{22}$ have square-root branch points and stay finite at $x_c$,
\begin{equation}\label{eq:f-local}
\begin{aligned}
f_{22}={}&0.2503+0.0714\,u^{1/2}+0.2459\,u\\
&+0.3112\,u^{3/2}-0.5410\,u^2+\dots,
\end{aligned}
\end{equation}
$\lambda^{\rm NS}_{\rm inst}$ has a weaker singularity, proportional to $u^{3/2}$, while $\tilde f_{22}$ diverges,
\begin{equation}\label{eq:ft-local}
\begin{aligned}
\tilde f_{22}={}&0.5000\,u^{-1/2}+0.6099+0.8800\,u^{1/2}\\
&+0.5886\,u+\dots,
\end{aligned}
\end{equation}
like $1/(\nu-\frac32)$.

The local expansions show how this branch point enters. Since $\nu-\frac32$ contains only half-integer powers of $u$, starting with $0.6530\,u^{1/2}$, every half-integer power of $u$ is $\nu-\frac32$ times a series in $u$. In \cref{eq:ft-local} the half-integer powers start at $u^{-1/2}$, so we first multiply $\tilde f_{22}$ by $\nu-\frac32$. Collecting the integer and the half-integer powers of $u$ in \cref{eq:f-local,eq:ft-local} therefore gives
\begin{equation}\label{eq:AB}
f_{22}=A+B\,\nu ,\qquad \Big(\nu-\frac32\Big)\tilde f_{22}=\tilde A+\tilde B\,\nu ,
\end{equation}
where $A$, $B$, $\tilde A$ and $\tilde B$ are series in $u=1-(x/x_c)^{3/2}$, i.e.\ analytic functions of $x$ near $x_c$. Going once around $x_c$ leaves them unchanged and sends $\nu\to3-\nu$: near $x_c$, $f_{22}$ and $\tilde f_{22}$ depend on the sheet only through $\nu$.

For $\ell=3$, the branch point of $\nu$ maps to $x_c=0.3171$, i.e.\ $r=3.15M$, again between the ISCO and the light ring. The PN series of $f_{33}$, $\tilde f_{33}$, $\tilde\delta_{33}$ and $\lambda^{\rm NS}_{\rm inst}$, and now also of $\delta_{33}$, have radius of convergence $x_c$. Near $x_c$,
\begin{equation}
f_{33}=A+B\nu,\qquad
\bigl(\nu-\tfrac52\bigr)\tilde f_{33}=\tilde A+\tilde B\nu.
\end{equation}
The PN series of each side of \cref{eq:exchange-amplitude} has radius of convergence $x_c$, while those of their sum, and of their difference divided by $\nu-\frac52$, converge up to $|x|=0.366$, beyond the light ring. This is $(M\omega/3)^{2/3}$ evaluated at the branch point of $\nu$ at $M\omega=0.6651$, where $\cos2\pi\nu=1$. The branch point at $M\omega=0.5978$, which maps to $x=0.341$, does not limit these series: there $\nu$ again equals $\frac52$, and the continuation around it is again $\nu\to5-\nu$.

\subsection{MST sums in $\Lambda$}
In this subsection we reconstruct the rational coefficients of the $\epsilon$-expansion of a ratio of MST sums that enters $\Lambda$, rather than those of $\Lambda$ itself. The sums and the expression of $\Lambda$ in terms of them will be presented later in \cref{eq:wf-UV,eq:wf-Lambda}. We use the same modular calculation and rational reconstruction as for $\nu$ in Secs.~IV.A and IV.B; the remaining factors in $\Lambda$ are kept in closed form.

{The factor $\Lambda$ of \cref{eq:wf-in} follows from the coefficients $a_n$ of the MST recurrence, \cref{eq:nu-rec}. \Cref{eq:nu-coef} gives $\beta_n$ and the product $\alpha_n\gamma_{n+1}$; separately they are the first two lines of
\ie\label{eq:wf-mst}
\alpha_n&=\frac{i\epsilon\kappa\,(n+\nu+1+s+i\epsilon)(n+\nu+1+s-i\epsilon)(n+\nu+1+i\tau)}{(n+\nu+1)(2n+2\nu+3)},\\
\gamma_n&=-\frac{i\epsilon\kappa\,(n+\nu-s+i\epsilon)(n+\nu-s-i\epsilon)(n+\nu-i\tau)}{(n+\nu)(2n+2\nu-1)},\\
\frac{a_n}{a_{n-1}}&=-\frac{\gamma_n}{D_n}\quad(n\ge1),\qquad \frac{a_n}{a_{n+1}}=-\frac{\alpha_n}{E_n}\quad(n\le-1),\qquad a_0=1.
\fe
The third line gives the solution that is minimal in both directions, \cref{eq:nu-minimal}, normalized to $a_0=1$; here $D_n$ and $E_n$ are those of \cref{eq:nu-inward}, evaluated at the final value of $\nu$. For the two exponents we set
\begin{equation}
a^{(\nu)}_n=a_n,\qquad a^{(-\nu-1)}_n=a_{-n},
\end{equation}
and define the two sums
\ie\label{eq:wf-UV}
U_q=\sum_{n\ge0}\frac{(-1)^n(2q+1)_n\,(q-1+i\epsilon)_n\,(q+1+i\tau)_n}{n!\,(q+3-i\epsilon)_n\,(q+1-i\tau)_n}\,a^{(q)}_n,\qquad
V_q=\sum_{n\le0}\frac{(-1)^n(q-1-i\epsilon)_n}{(-n)!\,(2q+2)_n\,(q+3+i\epsilon)_n}\,a^{(q)}_n,
\fe
written for $s=-2$, with $(z)_n$ as defined after \cref{eq:wf-sol}, also for negative $n$. The sums stop at $|n|=N$, the last row of \cref{eq:nu-trunc}, since $a_{\pm(N+1)}=0$. Then
\ie\label{eq:wf-Lambda}
\Lambda=\frac{U_{-\nu-1}V_\nu}{V_{-\nu-1}U_\nu}\,(2\kappa\epsilon)^{2\nu+1}\,e^{-i\pi(\nu+\frac12)}\,
\frac{\Gamma(-2\nu)^2\,\Gamma(\nu+3-i\epsilon)\,\Gamma(\nu+1-i\tau)\,\Gamma(\nu-1-i\epsilon)}
{\Gamma(2\nu+2)^2\,\Gamma(2-\nu-i\epsilon)\,\Gamma(-\nu-i\tau)\,\Gamma(-2-\nu-i\epsilon)} .
\fe
{In the MST formalism, the ratio of sums in \cref{eq:wf-Lambda} arises from matching the solution near the horizon to the solution in the far zone~\cite{Mano:1996vt,Sasaki:2003xr}. At $\chi=0$ it reduces to $\lambda^{\rm NS}_{\rm inst}$, and \cref{eq:wf-Lambda} to the last relation of \cref{eq:S-tails}. For $\ell=2$ and $\chi=0$,
\begin{equation}
\frac{U_{-\nu-1}V_\nu}{V_{-\nu-1}U_\nu}=1-\frac{125}{196}\,\epsilon^2+\dots .
\end{equation}}}

For $\chi\neq0$ we compute only $U_\nu$ and $V_\nu$; the sums $U_{-\nu-1}$ and $V_{-\nu-1}$ are obtained from $V_\nu$ and $U_\nu$, respectively, by the replacement $i\to-i$. For real $\epsilon$ the ratio is therefore
\begin{equation}
\frac{U_{-\nu-1}V_\nu}{V_{-\nu-1}U_\nu}=\Big|\frac{V_\nu}{U_\nu}\Big|^2 .
\end{equation}
The rows $n=-\ell$, $-\ell-1$ and $-2\ell-1$ are treated as in the computation of $\nu$. With the normalization $a_0=1$, the coefficients $a_n$ are series in $\epsilon$ without negative powers. However, the ratio $a_n/a_{n+1}$ at $n=-2\ell-1$ and the Pochhammer symbols with $n\le-(\ell-1)$ have leading power $\epsilon^{-1}$. We retain these as Laurent series and multiply them before performing any division, so that no term of $U_q$ or $V_q$ contains a negative power of $\epsilon$.

\subsection{Truncation orders and independent checks}
{To check both the reconstruction and the truncations, we repeat the calculation at the eight largest primes below $2^{60}$, none used for reconstruction. We raise the target from $v^{1000}$ to $v^{1006}$, retain three additional rows and orders, and move the far row $J$ outward. Every coefficient through $v^{1000}$ agrees modulo each of the eight primes. \Cref{tab:wf-cutoffs} lists the cutoffs and the number of comparisons.}

\begin{table}[h]

\caption{Cutoffs for $\ell=2$ and the target $v^{1000}$. All series of the recurrence \cref{eq:wf-rec}, hence $\nu$ and $\lambda$, are carried through $\epsilon^{J+2}$; $\eta_1$ from rows $J$ and $J+1$ is compared through $\epsilon^{501}$, which needs the inputs through $\epsilon^{501}$. In the MST recurrence $D_n$ and $E_n$ are started from $|n|=358$; beyond the special rows $a_n$ gains one power of $\epsilon$ per row.}
\label{tab:wf-cutoffs}
\begin{ruledtabular}
\begin{tabular}{lcc}
 & $\chi=0$ & $\chi\neq0$ \\ \hline
rows of $\xi_j$, $\eta_j$ kept & $j\le500$, through $\epsilon^{500}$ & $j\le503$, through $\epsilon^{501}$ \\
far row $J$; series through $\epsilon^{J+2}$ & $J=514$; $\epsilon^{516}$ & $J=529$; $\epsilon^{531}$ \\
harmonic of \cref{eq:wf-S} through & not needed ($c=0$) & $\epsilon^{335}$ \\
MST sums over; their series through; ratio kept through & $|n|\le358$; $\epsilon^{345}$; $\epsilon^{333}$ & $|n|\le342$; $\epsilon^{366}$; $\epsilon^{334}$ \\
primes below $2^{61}$ used & the 5040 largest & 5120 (4096 for the sums) \\
comparisons at the unused primes, zeros included & 72\,072 per mode & 267\,232 per mode and spin \\
\end{tabular}
\end{ruledtabular}
\end{table}

The row cutoffs follow from power counting. On the orbit, $\epsilon=2mv^3$ and $y\propto v$, so that
\begin{equation}\label{eq:wf-count}
\epsilon^k\,y^{-j}\ \propto\ v^{3k-j} .
\end{equation}
Through $v^{1000}$ we need the rows through $j=500$ for Schwarzschild and $j=501$ for Kerr, in both cases through order $\epsilon^{500}$. We verify the leading order of each row at every prime.

The radial recurrence requires more coefficients of $\nu$ and $\lambda$ than their 500PN expansions contain. A modification of either input at order $\epsilon^k$ first affects row $j=k+1$, at order $\epsilon^{k+1}$. By \cref{eq:wf-count}, it therefore changes the waveform at order
\begin{equation}
v^{3(k+1)-(k+1)}=v^{2k+2} ,
\end{equation}
and both inputs are needed through $\epsilon^{499}$.

{For Schwarzschild the frequency enters only as $i\omega$. The recurrences in $iv$ have rational coefficients, each stored as one residue modulo $p$. Even powers give the real part and odd powers the imaginary part. For Kerr we store four residues per coefficient, in the basis $1,i,\kappa,i\kappa$, and multiply using $i^2=-1$ and $\kappa^2=1-\chi^2$.

We reconstruct the first series in \cref{eq:wf-blocks} and the ratio of the second to the first. For Kerr we divide the ratio by $(1-\chi v^3)^{\frac23(2\nu+1)}$ before reconstruction. Exact multiplication recovers the second series. Reconstructing the real and imaginary parts separately from the amplitudes and phases gives a consistency check. For Kerr we reconstruct each of the four components separately.}

{For the seven spins with irrational $\kappa$, the intermediate series $\xi_j$, $\eta_j$, $U_q$ and $V_q$ contain terms proportional to $\kappa$. These terms cancel in the four amplitudes and phases and in the ratio of sums in \cref{eq:wf-Lambda}: their coefficients are rational, and the ratio is real. For $\chi=3/5$ and $4/5$, $\kappa$ itself is rational.

We discard a prime if a divisor has no inverse modulo $p$. In Kerr this can happen even for a nonzero divisor if its product with its conjugates under $i\to-i$ and $\kappa\to-\kappa$ vanishes modulo $p$. No prime had to be discarded. Reconstruction required about 4000 primes (3993 for the Schwarzschild quadrupole); smaller sets did not suffice.

The unused primes check the reconstructed coefficients, including the vanishing $\kappa$ components. Increasing the cutoffs tests the truncations; comparing rows $J$ and $J+1$ also tests the input $\nu$. These checks do not prove exactness, since we have no a priori bound on the size of the coefficients.}

{For $\chi=0$ we reproduce all 130 distinct coefficients printed in Ref.~\cite{Cipriani:2026xmx} for $\ell=m=2,\dots,5$. The relation between their factors and ours is given in Sec.~I of this Supplemental Material. For the $(2,2)$ mode the first terms, valid at all ten spins, are
\ie\label{eq:wf-check}
f_{22}e^{i\delta_{22}}&=1-\frac{43}{21}v^2-\Big(\frac{4\chi}{3}+\frac{17i}{3}\Big)v^3+\Big(\chi^2-\frac{536}{189}\Big)v^4+\mathcal O(v^5),\\
\tilde f_{22}e^{i\tilde\delta_{22}}&=1-\frac{10}{107}v^2-\Big(\frac{32\chi}{9}-\frac{8i}{3}\Big)v^3+\Big(\frac{59603}{4494}-\frac{4\chi^2}{21}\Big)v^4+\mathcal O(v^5).
\fe
Setting $v^2=x$ and $\chi=0$, the modulus of the first line reproduces the leading terms of $f_{22}$ quoted in the Letter,
\begin{equation}
f_{22}=1-\frac{43}{21}x-\frac{536}{189}x^2+\dots .
\end{equation}}

\end{widetext}

\end{document}